\documentclass[trackchanges, twocolumn, twocolappendix]{aastex701}

\definecolor{revgreen}{rgb}{0,0.55,0}

\definecolor{revlightblue}{rgb}{0.25,0.65,0.95}

\defcitealias{Setzmann1991}{SW91}
\defcitealias{Gao2023}{G23}
\defcitealias{Bethkenhagen2017}{B17}
\defcitealias{Haldemann2020}{H20}
\defcitealias{Tejada2025b}{T25}

\graphicspath{{figures/}{./}}

\hypersetup{
  colorlinks=true,
  linkcolor=blue,
  citecolor=blue,
  urlcolor=blue
}

\usepackage{lipsum}
\usepackage{amsmath}
\usepackage{needspace}
\usepackage{mathtools}
\usepackage[above]{placeins}
\usepackage{tikz}
\usetikzlibrary{shapes.geometric, arrows.meta, positioning, calc}
\usepackage[ruled,vlined,linesnumbered]{algorithm2e}
\usepackage{listings}
\begin{document}

\title{Equations of State of Methane and Ammonia for Planetary Interior Modeling}

\correspondingauthor{Roberto Tejada Arevalo}
\email{roaareva@ucsc.edu}
\author[0000-0001-6708-3427]{Roberto Tejada Arevalo}
\affiliation{Department of Astronomy \& Astrophysics, University of California, Santa Cruz, CA 95064, USA}
\email[]{roaareva@ucsc.edu} 
\author[0000-0001-5115-4833]{Kennedi White}
\affiliation{Department of Earth and Planetary Sciences, University of California Santa Cruz, CA 95064, USA}
\email{kwhite11@ucsc.edu} 
\author[0000-0002-9843-4354]{Jonathan J. Fortney}
\affiliation{Department of Astronomy \& Astrophysics, University of California, Santa Cruz, CA 95064, USA}
\email{jfortney@ucsc.edu} 

\begin{abstract}

Heavy elements in planetary interior models are usually modeled as water and silicates.
However, methane and ammonia are likely abundant in the interiors of the Solar System gas and ice
giant planets, and probably of many exoplanets.
We present new equations of state (EOSs) for methane and ammonia that extend from 1 mbar to 100~Mbar and from 50 K to 30{,}000~K, 
bridging the gap between laboratory measurements and first-principles simulations. 
For each species, we fit a single Helmholtz free energy to the fluid under the constraints of
thermodynamic stability and match it to the reference equations and free-energy models of the
solids. Every tabulated quantity derives from one of these free energies, so the adiabats are true
isentropes. The EOSs reproduce the reference equations and first-principles data and predict shock
Hugoniots. We provide tables that include the phase
transitions and follow the methods of the AQUA water tables. We identify gaps in the EOS literature that matter for the
interiors of Uranus, Neptune, and sub-Neptunes and that future first-principles calculations and
experiments could target. Interior models of Uranus and Neptune can now include methane and ammonia when inferring ice-to-rock ratios, to test whether they are ice or rock giants. We compute mass-radius relations with pure methane, ammonia, and water, and find that methane-rich sub-Neptunes are larger than water-rich
ones of the same mass by $\sim$10\%, adding ice composition as a further degeneracy in interpreting their radii.

\end{abstract}


\section{Introduction} \label{sec:intro}

Beyond the snow line, giant planets may be rich in volatile ices, including water, methane, and
ammonia \citep{Pollack1996Icarus, Owen1999Nature, DodsonRobinson2009, Helled2020}. Mixtures
of these ices have long been thought to make up a significant fraction of the ice giants, Uranus and
Neptune \citep{Nellis1988, Hubbard1991, Nellis1997}. Jupiter and Saturn may also harbor
substantial quantities of methane and ammonia \citep{Karkoschka1998,Atreya1999}. As such, these ices
may be crucial in shaping the thermal and structural evolution of ice giants
\citetext{\citealp[hereafter \citetalias{Bethkenhagen2017}]{Bethkenhagen2017}; \citealp[hereafter
\citetalias{Tejada2025b}]{Tejada2025b}; \citealp{Militzer2024b, Militzer2025}}.

Since planetary interiors may span several orders of magnitude in pressure
and temperature, the
multi-phase water equation of state (EOS) AQUA \citep[][hereafter
\citetalias{Haldemann2020}]{Haldemann2020}, which covers much of the necessary pressure-temperature range, has enabled more
physically realistic interior models of gas giants, ice giants, and sub-Neptunes \citetext{e.g.,
\citealp{Sur2024a, CanoAmoros2024, Tejada2025a}; \citetalias{Tejada2025b}; \citealp{Lin2024,
Morf2025, Tejada2026a, Amoros2026b}}, as well as models of the deep atmosphere of
Jupiter \citep{Zhang2026AlkaliJupiter}. For Uranus and
Neptune, interior models have long been used to infer the ice-to-rock ratios
\citetext{\citealp{Podolak1995, Helled2011, Nettelmann2013a, Morf2024}; \citetalias{Tejada2025b};
\citealp{Morf2025}}. However, these ratios have mostly been explored with water and rock, with only
limited exploration of the dependence on methane and ammonia \citetext{\citetalias{Bethkenhagen2017};
\citetalias{Tejada2025b}; \citealp{Amoros2026b}}, partly due to the lack of comprehensive EOSs for these species. Indeed,
the interpretation of the gravity field of Uranus may depend on mixtures of water, methane,
and ammonia \citep{Lin2024}. Beyond their deep interior structure, Uranus and Neptune may be experiencing various kinds of ice phase separation \citep{Bailey2021, Gupta2025b, Tejada2025b, Howard2025, Militzer2024b, Amoros2026b,
Gupta2026}. Beyond the Solar System, \citet{Helled2015} found that the masses and
radii of several sub-Neptunes are also consistent with methane-rich interiors, but interior structure studies of sub-Neptunes
and water worlds remain subject to the same limitation of water-rock mixtures
\citep{Fortney2007, Seager2007MASS-RADIUSEXOPLANETS, Valencia2013, Howe2014, Madhusudhan2021,
Luque2022, Vazan2022ARock, Aguichine2025a}. Like Uranus and Neptune, sub-Neptune exoplanets may also be experiencing phase separation of volatile ices and silicates from hydrogen \citep{Howard2025, Piaulet-Ghorayeb2025,
Tejada2026a, Gupta2025b}.

Currently, no single available EOS of methane or ammonia covers the pressures and temperatures of
these planets as comprehensively as the AQUA EOS, limiting studies of the general influences of methane and ammonia. In this work, we present new EOS tables of methane and ammonia that extend from
1~mbar to 100~Mbar and from 50 to 30{,}000~K.\footnote{Available on Zenodo
(\url{https://doi.org/10.5281/zenodo.23748661}) upon the acceptance of this manuscript for
publication.} For each species, the tables join the reference EOS of the fluid
\citetext{methane, \citealp[][hereafter \citetalias{Setzmann1991}]{Setzmann1991}; ammonia,
\citealp[][hereafter \citetalias{Gao2023}]{Gao2023}}, which reproduces laboratory measurements, and
EOSs of the solids to a single Helmholtz free energy.
We fit this free energy to the reference EOS and first-principles simulations
\citepalias{Bethkenhagen2017}, and for methane also to classical simulations, virial
coefficients, and laboratory measurements of the hot, low-density fluid between them, which
together constrain a thermodynamically consistent fluid across the gap. Like AQUA, the tables include the phase transitions and can be
combined with other EOSs to model the interiors of giant planets and sub-Neptunes.

This work is organized as follows. Section~\ref{sec:methods} describes the construction of the tables, including the functional form
of the free energy, the constrained fit, and the treatment of the phase transitions.
Section~\ref{sec:results} delivers and compares the tables with the reference equations, the first-principles
data, and shock Hugoniots, tests their thermodynamic consistency, and applies them to the
mass--radius relations of sub-Neptunes. We discuss our results and offer concluding remarks in
Section~\ref{sec:conclusion}.

\section{Methods}\label{sec:methods}

\begin{figure*}[t!]
\centering
\includegraphics[width=\textwidth]{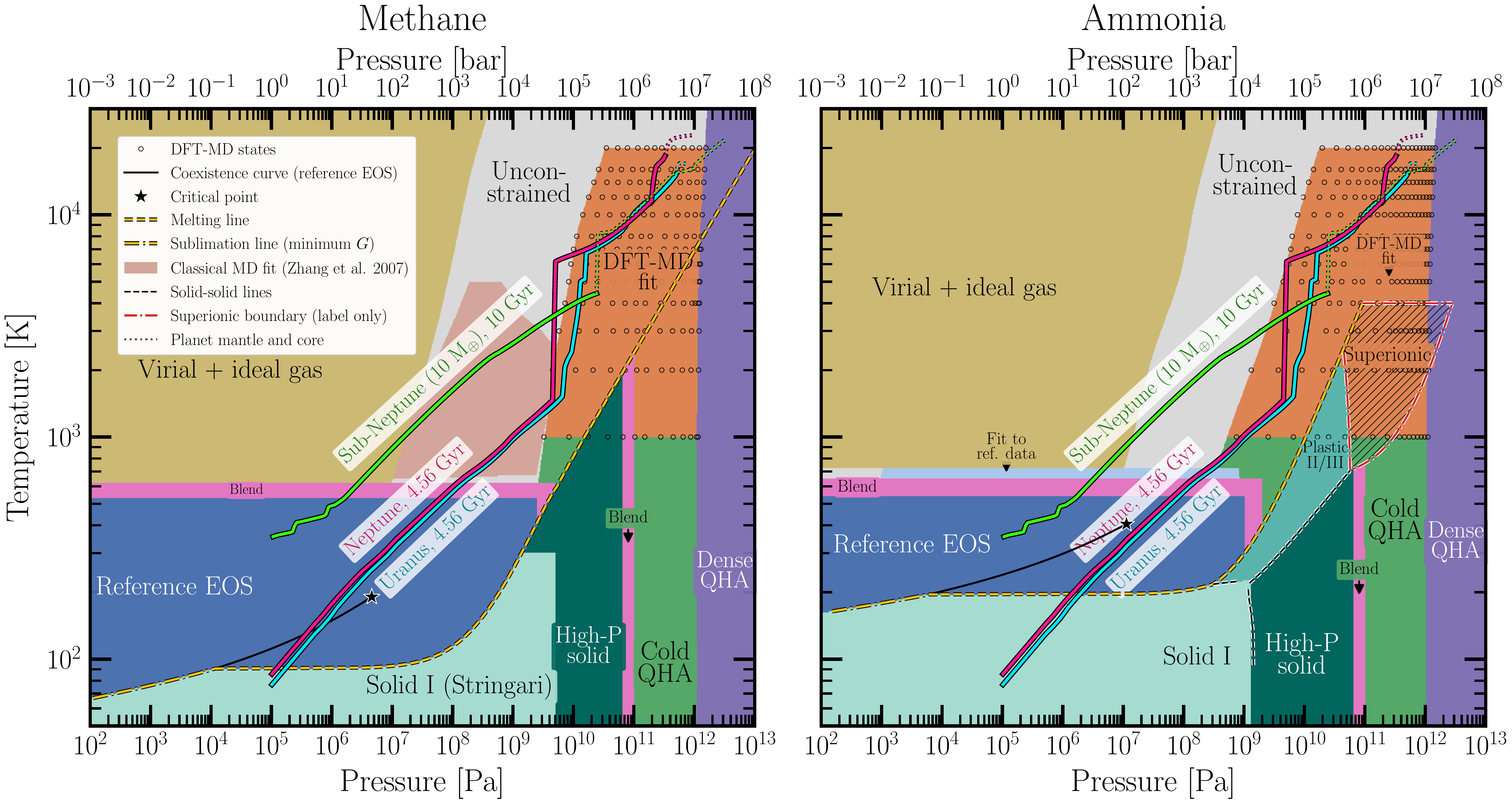}
\caption{
Pressure--temperature coverage of the EOSs in the delivered tables of methane (left) and ammonia (right). Blue marks the reference equations, teal the solids, and pink the bands where two EOSs of the same phase are blended (Method~2 of \citetalias{Haldemann2020}). Other colors mark the data class that constrains each node of the fitted surface (Table~\ref{tab:data}),
with light brown for the nodes of methane that the data between the dilute gas and the lowest DFT-MD
isochores constrain (Section~\ref{sec:data}). Gray marks nodes where no data enter the fit, and
circles mark the DFT-MD states.
Black lines show the vapor--liquid coexistence curve of
the reference EOS, ending at its critical point (star),
gold dashed lines the melting line, black dashed lines the solid--solid lines of ammonia,
and red dash-dotted lines the superionic boundary. Cyan and magenta lines show the
temperature--pressure profiles of the Uranus and Neptune evolution models computed with
\texttt{APPLE} \citep{Sur2024a} at 4.56~Gyr, with methane, ammonia, and water in the
solar C:N:O ratio of 4:1:7. The green line shows the 10~M$_\oplus$ hot-mantle-start
sub-Neptune of \citet{Tejada2026a}, recomputed with \texttt{ORCHARD} \citep{Tejada2026b}, at 10~Gyr. Its
envelope of hydrogen, helium, and water ($Z = 0.5$) lies above a silicate mantle and an iron core,
and dotted lines mark the mantles and cores of all three planets.
We note that between 1 and 10~bar, the Uranus and Neptune profiles lie in the solid region
of ammonia (Solid I), and both planets appear to be depleted of nitrogen relative to sulfur
\citep{Molter2021,Tollefson2021} and methane \citep{Karkoschka2011,Sromovsky2011}.}
\label{fig:phases_cov}
\end{figure*}

For a fluid of fixed composition, the internal energy ($U$) is described by the first law of
thermodynamics,
\begin{equation}\label{eq:first_law_du}
    dU = TdS - PdV = TdS + \frac{P}{\rho^2}d\rho,
\end{equation}
where $T$, $P$, $\rho$, and $S$ are the local temperature, pressure, mass density, and specific
(i.e., per mass)
entropy, respectively, and $V = 1/\rho$ is the specific volume.
With the Helmholtz free energy defined as $F = U - TS$, Equation~\ref{eq:first_law_du} becomes \begin{equation}\label{eq:first_law_f}
    dF = -SdT + \frac{P}{\rho^2}d\rho.
\end{equation}
The natural variables of $F$ are $\rho$ and $T$, which are also the variables of every data source
we fit, since the reference equations fitted to laboratory measurements and density functional
theory molecular dynamics (DFT-MD) simulations both fix density and temperature, and the other
data of Section~\ref{sec:data} are likewise given at a known density and temperature. Hence,
$F(\rho,T)$
is a fundamental relation in the data variables. By inspection,
\begin{equation}\label{eq:SP}
    S = -\left(\frac{\partial F}{\partial T}\right)_\rho, \qquad P = \rho^2\left(\frac{\partial
    F}{\partial \rho}\right)_T,
\end{equation}
and $U = F + TS$. 
The specific heat at constant volume is

\begin{equation}\label{eq:cv}
    c_V = -T\left(\frac{\partial^2 F}{\partial T^2}\right)_\rho,
\end{equation}
and the two pressure derivatives are
\begin{align}
    \left(\frac{\partial P}{\partial \rho}\right)_T &= 2\rho\left(\frac{\partial F}{\partial
    \rho}\right)_T + \rho^2\left(\frac{\partial^2 F}{\partial \rho^2}\right)_T, \label{eq:dpdrho}\\
    \left(\frac{\partial P}{\partial T}\right)_\rho &= \rho^2\,\frac{\partial^2
    F}{\partial\rho\,\partial T}, \label{eq:dpdt}
\end{align}
and since the mixed second derivatives of $F$ are equal, $\partial^2F/\partial\rho\,\partial T
= \partial^2F/\partial T\,\partial\rho$, they give the Maxwell relation,

\begin{equation}\label{eq:maxwell}
    \left(\frac{\partial S}{\partial \rho}\right)_T = -\frac{1}{\rho^2}\left(\frac{\partial
    P}{\partial T}\right)_\rho.
\end{equation}
When $P$, $S$, and $U$ are derived from the same $F$, Equation~\ref{eq:maxwell} must hold by
construction, regardless of how well $F$ is fitted.
In contrast, when these quantities are interpolated from separate tables, they satisfy Equation~\ref{eq:maxwell} only to within the interpolation error \citep{Swesty1996ThermodynamicallyTables}, leading to increasing discrepancies in the adiabatic
temperature gradient \citep{Muller2026ResizingRadii}, and the tabulated entropy need not stay
constant along the resulting adiabats \citep[e.g.,][]{Aguichine2025a}.

A thermodynamically consistent EOS must also satisfy intrinsic thermodynamic stability, which requires $F$ to 
be concave in $T$ and convex in $V$ \citep{Callen1985}. By Equations~\ref{eq:cv} and \ref{eq:dpdrho}, this that
means \begin{equation}\label{eq:stability}
    c_V > 0, \qquad \left(\frac{\partial P}{\partial \rho}\right)_T > 0.
\end{equation}%

\subsection{\texorpdfstring{Existing CH$_4$ and NH$_3$ EOS coverage}{Existing CH4 and NH3 EOS coverage}}\label{sec:why}

The interiors of planets can span many orders of magnitude in temperature and pressure, nominally from 100 K to $\sim$100{,}000~K,
encompassing their atmospheres and their innermost regions.
Tables of ammonia and methane have thus far only covered limited ranges of temperature and pressure, and modeling
the interiors of cold, ice-rich planets, such as Uranus and Neptune, may require broader coverage at low pressures and temperatures. As such, the delivered tables join the four EOSs for methane and five for ammonia listed in Table~\ref{tab:phases}. For the cool fluid we use the laboratory reference EOS of
\citetalias{Setzmann1991} for methane, valid from the melting
line to 625~K, and that of \citetalias{Gao2023} for ammonia, valid
from the triple point at 195.5~K to 725~K.
The DFT-MD simulations of \citetalias{Bethkenhagen2017} cover the hot, dense fluid at 1000--20{,}000~K,
from 0.6 to 4.5~g~cm$^{-3}$ for methane and from 0.5 to 5.25~g~cm$^{-3}$ for ammonia. Between the
two lies a gap 
of a few hundred kelvin. Our fitted
free energy (Sections~\ref{sec:form}--\ref{sec:data} and Appendix~\ref{app:fit}) bridges this gap and carries the fluid to
30{,}000~K and, within the tables, to 13 and 14~g~cm$^{-3}$. For solid methane below
300~K we use the Gibbs-energy EOS of \citet{Stringari2021}.
The other solids have
published EOSs only at room temperature or from calculations over a limited range, so we fit
quasi-harmonic free energies of our own, in which the lattice vibrations are harmonic with
frequencies that depend on density, to these EOSs and to measurements of each phase
(Section~\ref{sec:phases}).
Figure~\ref{fig:phases_cov}
maps these EOSs in pressure--temperature space, along with the Uranus and Neptune evolution model
profiles of \citetalias{Tejada2025b} at 4.56~Gyr, and a high-metallicity 10~M$_\oplus$ sub-Neptune
model from \citet{Tejada2026a}.

Large parts of these planets' interiors cross the sparsely sampled region between the
reference EOSs and the DFT-MD data. There, static measurements reach 723~K for methane
\citep{Shmonov1993, Abdulagatov1996, Seitz1996} and about 840~K for ammonia \citep{Pimputkar2016,
Steigerwald2024}, and classical simulations cover methane up to about 4000~K \citep{Belonoshko1991,
Duan1992b, Zhang2007, Jiang2022}. Wide-range model EOSs built for shock or geological conditions
\citep{Kerley1980, SaxenaFei1987, Belonoshko1992, Duan1992a, Churakov2003, Mulford2014}
also span this region, but their calibration data lie at or below about 725~K or at shock
densities.
Of these, the static measurements of \citet{Abdulagatov1996} and
\citet{Seitz1996} and the classical simulations of \citet{Zhang2007} enter our fit of methane,
together with ab initio virial coefficients at lower density
(Section~\ref{sec:data}).

\begin{table*}
\caption{
Phases and EOSs of the delivered $(P,T)$ tables, with the range each EOS covers in the tables. Neighboring rows meet along the curved phase lines of Figure~\ref{fig:phases_cov}, so their ranges overlap, but each node uses one EOS except in the blend bands.}\label{tab:phases}
\footnotesize
\begin{tabular*}{\textwidth}{@{\extracolsep{\fill}}lll}
\hline\hline
Phase (EOS) & Pressure & Temperature [K] \\
\hline
\multicolumn{3}{c}{Methane} \\
\hline
Vapor, liquid, supercritical fluid$^{a}$ & 1~mbar--5~GPa & 66--625 \\
Fluid$^{b}$ & 1~mbar--100~Mbar & 531--30{,}000 \\
Solid I$^{c}$ & 1~mbar--5~GPa & 50--300 \\
Solid I, A, B, HP$^{d}$ & 1.6--100~GPa & 50--2400 \\
Solid above 100~GPa$^{e}$ & $>$100~GPa & 50--$T_m$ \\
Melting line$^{f}$ & $\ge$0.12~bar & $\ge$90.7 \\
Sublimation line$^{g}$ & $\le$0.12~bar & $\le$90.7 \\
\hline
\multicolumn{3}{c}{Ammonia} \\
\hline
Vapor, liquid, supercritical fluid$^{a}$ & 1~mbar--2~GPa & 161--653 \\
Fluid$^{b}$ & 1~mbar--100~Mbar & 544--30{,}000 \\
Solid I$^{h}$ & 1~mbar--1.3~GPa & 50--224 \\
Solid II and III (plastic)$^{i}$ & 0.3--57~GPa & 217--2400 \\
Solid IV and V$^{j}$ & 1.3--100~GPa & 50--760 \\
Superionic (label only)$^{k}$ & $\ge$45~GPa & 710--4000 \\
Melting line$^{f}$ & $\ge$0.06~bar & $\ge$195.5 \\
Sublimation line$^{g}$ & $\le$0.06~bar & $\le$195.5 \\
Solid--solid lines$^{l}$ & & \\
\hline
\end{tabular*}
\tablecomments{$T_m$ is the melting temperature, where the solids end. EOSs of the same
phase are blended where they meet (Section~\ref{sec:phases}). Entries marked ``This work'' are
quasi-harmonic fits (Equation~\ref{eq:Fsolid}) to the EOSs cited and to the measurements listed in
Appendix~\ref{app:solids}.
$^{a}$\citetalias{Setzmann1991} (methane) and \citetalias{Gao2023} (ammonia).
$^{b}$Our fitted surface, fit to \citetalias{Setzmann1991} or \citetalias{Gao2023}, to
\citetalias{Bethkenhagen2017}, and, for methane, to the data between them listed in
Table~\ref{tab:data}.
Above 2.5~GPa (methane) and 1~GPa (ammonia), it reaches down to $T_m$.
$^{c}$\citet{Stringari2021}.
$^{d}$This work, \citet{Meyer2022}.
$^{e}$Our fitted surface, blended with the solid over 63--100~GPa.
$^{f}$\citetalias{Setzmann1991}, \citet{Abramson2011}, and \citet{Wang2026b} (methane),
\citet{Ninet2008} and \citetalias{Gao2023} (ammonia).
$^{g}$Minimum Gibbs energy of the solid and the reference vapor.
$^{h}$This work, \citet{Fortes2003}.
$^{i}$This work, \citet{Otto1989} and \citet{Willman2025}.
$^{j}$This work, \citet{Datchi2006}.
$^{k}$Our fitted surface, with the superionic lines of \citet{Ninet2012} and \citet{Queyroux2019}.
$^{l}$\citet{Mills1982}, \citet{Ninet2008}, and \citet{Huang2020}.}
\end{table*}

\subsection{Functional form}\label{sec:form}

We follow the multi-parameter reference equations
of \citetalias{Setzmann1991} and \citetalias{Gao2023} and work with the reduced density $\delta = \rho/\rho_c$
and inverse reduced temperature $\tau = T_c/T$, where $\rho_c$ and $T_c$ are the critical density
and temperature of each reference equation.
These equations express the reduced free energy as $F/(R_sT) = \alpha^0 + \alpha^r$, where $\alpha^0$ is the ideal-gas term, $\alpha^r$ is a residual built from empirical terms, and $R_s = R/M$ is the specific gas constant, with $R$ the molar gas constant and $M$ the molar mass.
We keep this structure and replace the residual, so that
\begin{equation}\label{eq:F}
    F(\rho,T) = R_s T\left[\alpha^0(\delta,\tau) + \alpha^{\rm exc}(\rho,T)\right] + u_{\rm
    cold}(\rho),
\end{equation}
where $\alpha^{\rm exc}$ is a fitted excess \citep[e.g.,][]{Mazevet2019} and $u_{\rm cold}$ is a
fixed, temperature-independent cold curve \citep[e.g.,][]{Benedict2014, McHardy2018}.%

The ideal-gas term follows from the molecular partition function, with translation and rotation
contributing $c\ln\tau$ ($c \approx 3$) and each vibrational mode a Planck--Einstein term,
\begin{equation}\label{eq:alpha0}
    \alpha^0 = \ln\delta + a_1 + a_2\tau + c\ln\tau + \sum_k v_k\ln\!\left(1 -
    e^{-\theta_k\tau}\right).
\end{equation}
We adopt $c$ and the vibrational-term coefficients $v_k$ and reduced characteristic temperatures $\theta_k$ from \citetalias{Setzmann1991} and \citetalias{Gao2023}.
The zeros of $U$ and $S$ drop out of every measurable derivative, 
and we refer to a choice of these zeros as a ``gauge''. 
Changing $a_1$ or $a_2$ moves every value of $S$ or $U$, respectively, by the same constant and does not affect 
the pressure or the second derivatives.
We set $a_2 = 0$, measuring energy from the ground state of the isolated molecule, and
choose $a_1$ so that the ideal-gas entropy at 298.15~K and 1~bar equals the third-law standard
entropy \citep{Chase1998}.

At high density, the pressure arises primarily from intermolecular repulsion and depends only weakly
on temperature. Condensed-matter EOSs therefore separate a temperature-independent cold energy from
a thermal part \citep{Poirier2000}.
We construct $u_{\rm cold}$ from the DFT-MD data prior to
fitting. Each DFT isochore follows a line $P = P_{\rm cold} + bT$ between 1000 and 6000~K to within
a few percent, and we fit the intercepts $P_{\rm cold}(\rho)$ with the Vinet form \citep{Vinet1987},
\begin{equation}\label{eq:vinet}
    P_{\rm V} = 3K_0\,\frac{1-x}{x^2}\,\exp\!\left[\tfrac{3}{2}(K_0'-1)(1-x)\right],
\end{equation}
where $x = (\rho_0/\rho)^{1/3}$, and $\rho_0$, $K_0$, and $K_0'$ are the zero-pressure density, the
bulk modulus, and its pressure derivative, respectively.

The fitted excess is

\begin{equation}\label{eq:aexc}
\begin{split}
    \alpha^{\rm exc} = {}&\delta\,A(y) + \delta\,e^{-(\delta/\delta_v)^2}A_2(y)\\
    &+ \delta^2\,\Psi(x,y) + g(\rho)\,f(\ln T),
\end{split}
\end{equation}
where $x$ and $y$ are scaled forms of $\ln\rho$ and $\ln T$ that map the fitting domain,
$10^{-3}$--$60$~g~cm$^{-3}$ and 50--30{,}000~K, onto $[-1,1]$. Here, $A(y)$, $A_2(y)$, and
$\Psi(x,y)$ are quartic B-splines \citep{deBoor1978} with 13, 13, and $20\times13$ basis
functions, and $f$ is a quartic B-spline in $\ln T$ with 9, for 295 coefficients for methane,
while ammonia omits the second and last terms, for 273. Each basis function is nonzero over only
five knot intervals, so each coefficient shapes a local patch of the $(\rho,T)$ plane.

The second term corrects the second virial coefficient of the dilute gas and decays above
about 0.05~g~cm$^{-3}$. The last term shifts the free energy of the dense fluid by a function of
temperature alone, with a weight $g(\rho)$ that rises from zero at 0.02~g~cm$^{-3}$ to one at the
lowest DFT-MD isochore and returns to zero above the DFT-MD densities, and with $f$, $f'$, and $f''$
zero at and below 1000~K, where primes denote derivatives with respect to $\ln T$. Where $g = 1$,
it leaves $P$ unchanged and shifts $U$, $S$, and $c_V$ by $-R_sTf'$, $-R_s(f + f')$, and $-R_s(f' +
f'')$, respectively. Since $\zeta - 1$, with $\zeta = P/(\rho R_sT)$ the compressibility factor,
is the derivative of the residual free energy in units of $R_sT$ with respect to $\ln\rho$,
lowering the pressures between the dilute gas and the lowest DFT-MD isochore requires a lower free
energy on that isochore, which the shift provides without moving the DFT-MD pressures.

\subsection{Constrained fit}\label{sec:fitting}

Every quantity in Equations~\ref{eq:SP}--\ref{eq:dpdt} is a linear operation on $F$, which is
linear in the spline coefficients $\boldsymbol\theta$. Each quantity $q$ is therefore affine in the
coefficients,
\begin{equation}\label{eq:affine}
    q(\rho,T) = q_0(\rho,T) + \mathbf{M}_q(\rho,T)\,\boldsymbol\theta,
\end{equation}
where $q_0$ is its value for the ideal gas plus the cold curve (low- and high-density limits, respectively), and $\mathbf{M}_q$ is a row of
295 known coefficients for methane and 273 for ammonia (Equation~\ref{eq:aexc}).

Each data point contributes a dimensionless residual $r_i$, such as the fractional pressure error or the energy error in units of $R_sT$, which is affine in $\boldsymbol\theta$ and in the DFT-MD energy offset $\Delta u$ (Section~\ref{sec:data}). We minimize \begin{align}
    \Phi = &\sum_k \frac{w_k}{N_k}\sum_{i\in k}\left(\frac{r_i}{\sigma_i}\right)^2 \nonumber\\
    &+ \lambda\,\boldsymbol\theta^{\top}\mathbf{R}\,\boldsymbol\theta +
    \eta\,\lVert\boldsymbol\theta\rVert^2, \label{eq:objective}
\end{align}
where the first term measures the misfit to the data and the last two, with weights $\lambda$
and $\eta$, penalize the coefficients. In the first term, each data class $k$ has $N_k$ points and weight $w_k$, and
$\sigma_i$ is the assumed uncertainty of each residual, set by experimental precedent from
\citetalias{Setzmann1991} and \citetalias{Gao2023}, or,
for the data between the dilute gas and the lowest DFT-MD isochores, by the uncertainties estimated
in Appendix~\ref{app:fit}. The matrix $\mathbf{R}$
penalizes the squared second differences between neighboring coefficients \citep{Eilers1996}, so the
surface continues smoothly into empty regions. The last term is a ridge penalty 
\citep{Hoerl1970}, which pulls
$\alpha^{\rm exc}$ toward the ideal-gas and cold-curve limits.

We minimize $\Phi$ subject to bounds imposed at points across the fitting domain. Lower bounds on
$c_V$, $(\partial P/\partial\rho)_T$, and $(\partial P/\partial T)_\rho$ keep the surface stable
(Equation~\ref{eq:stability}) everywhere outside the vapor--liquid dome and the reference
region, below 531~K and 5~GPa for methane and below 544~K and 2~GPa for ammonia. Within the
dome, the surface must carry the van der Waals loop of the reference equations. In the reference
region the tables take the fluid directly from the reference equations
(Section~\ref{sec:phases}), and only the bounds on $c_V$ and $S$ and on the depth of any loop
apply. Since a smooth spline cannot follow the stiff cold liquid, imposing the mechanical bounds in
this region would flatten the heat capacity and thermal pressure of the dense fluid up to the DFT-MD
data. Where no data enter the fit, the surface is kept within physical values by floors on the
stiffness $\chi_\rho = (\partial\ln P/\partial\ln\rho)_T$ and the compressibility factor and by
ceilings on $c_V$ and the Gr\"uneisen parameter $\gamma_G = (\partial P/\partial T)_\rho/(\rho
c_V)$. Appendix~\ref{app:fit} lists the full set of constraints.

\subsection{Data}\label{sec:data}

For each species, we fit a single Helmholtz free energy that describes the fluid in all of
its states, from the dilute vapor and the cold liquid, joined by a van der Waals loop inside the
vapor--liquid dome, to the hot, dense fluid of the DFT-MD simulations. The solids have free energies
of their own, which enter only when we assemble the delivered $(P,T)$ tables together with the
reference equations (Section~\ref{sec:phases}).
We fit it to the classes of data listed in Table~\ref{tab:data}.
Figure~\ref{fig:phases_cov} shows each class of data corresponding to
the phases. From the reference equations of \citetalias{Setzmann1991} and
\citetalias{Gao2023} we take $P$, $U$, $S$, and $c_V$ on a grid within their validity ranges, using
only their residual part paired with our $\alpha^0$, so that the two share one gauge. We leave out
the vapor--liquid dome, the near-critical states, and the stiff, cold liquid, which a smooth spline
cannot follow and which the delivered tables take directly from the reference equations
(Section~\ref{sec:phases}). From the 165 methane and 243 ammonia DFT-MD states of
\citetalias{Bethkenhagen2017} we fit the pressures as published and the energies up to a free
constant $\Delta u$, after replacing the classical energy that the simulations give each
intramolecular vibration with its Planck--Einstein value \citep{Shimanouchi1972}. This removes a
spurious jump in heat capacity between the two data sets.

Below 1000~K at DFT densities and beyond the densest DFT isochores, a quasi-harmonic anchor treats
the external modes of each molecule, its three translations and three rotations, as a Debye
solid, as \citet{Kerley1980} did for solid methane,
so that $(\partial P/\partial T)_\rho \to 0$ and $c_V \propto T^3$ as $T \to 0$.
In the hot, dilute gas of methane, the second and third virial coefficients of
the ab initio potential of \citet{Hellmann2008}, joined to those of \citetalias{Setzmann1991}
below 625~K, constrain $\zeta$ up to 0.03~g~cm$^{-3}$, and thus $A(y) + A_2(y)$ in
Equation~\ref{eq:aexc}. The series in these two coefficients also constrains the pressure at
0.06--0.15~g~cm$^{-3}$ and 1300--5000~K. For ammonia, a Lennard-Jones second virial coefficient
\citep{Hirschfelder1954}, fitted to that of \citetalias{Gao2023}, constrains $A(y)$.

Between 0.03~g~cm$^{-3}$ and the lowest DFT-MD isochores, the fit of methane uses measured
and simulated pressures. The static measurements of \citet{Abdulagatov1996} and
\citet{Seitz1996} constrain the fluid at 573--673~K, the eighth-order virial EOS of
\citet{Hellmann2022} at 650--1200~K and up to 0.15~g~cm$^{-3}$, and the classical
molecular dynamics simulations of \citet{Zhang2007}, which treat methane as a single
Lennard-Jones site, at 147 states at 673--2573~K and 0.1--0.6~g~cm$^{-3}$. This potential is
stiffer than the real fluid at high density, so we divide the simulated pressures by a correction
factor calibrated against virial, reference, and shock data (Appendix~\ref{app:fit}), which grows
from below 1\% at 0.1~g~cm$^{-3}$ to 7--9\% near 0.6~g~cm$^{-3}$. Above 2500~K, where the
simulations end, a Lennard-Jones fluid \citep{Thol2016} with parameters fitted to the
simulations of \citet{Zhang2007} serves as a loose prior on $\zeta$, and below 3000~K it also
constrains $c_V$ at 0.03--0.3~g~cm$^{-3}$. For ammonia, no data enter the fit at these densities,
and Section~\ref{sec:agreement} compares the surface with measurements and simulations there.
Appendix~\ref{app:fit} gives the uncertainty and weight of each class and the data we use only as
checks.

As in the reference equations, we treat both molecules as chemically intact, although methane is
predicted to form heavier
hydrocarbons above 95~GPa \citep{Gao2010}, ammonia to become unstable above about 460~GPa
\citep{Qian2016}, and both to decompose in chemical equilibrium at 1~bar above about 820 and
450~K, respectively \citep{Chase1998}.
In laser-heated diamond-anvil cells at 2--5~GPa and 1000--1500~K, methane partly converts to
ethane, propane, butane, hydrogen, and graphite \citep{Kolesnikov2009}, although it is not yet known
whether this conversion reflects the equilibrium of pure methane or depends on catalysis and
reaction kinetics in the heated cells. These conditions lie where the classical
simulations that enter the fit meet the lowest DFT-MD isochore, and both treat methane as intact.
Without a catalyst, ammonia decomposes only slowly at
730--840~K and 0.1--0.25~GPa \citep{Pimputkar2016, Steigerwald2018}, so that its fluid stays
molecular on the time scales of those experiments.

\begin{deluxetable}{lll}
\tablewidth{0pt}
\tabletypesize{\footnotesize}
\tablecaption{Data classes entering the fit.\label{tab:data}}
\tablehead{\colhead{Class} & \colhead{Fitted} & \colhead{Region}}
\startdata
Reference EOS$^{a}$ & $P$, $U$, $S$, $c_V$ & 95--725~K, $P \le 1$~GPa \\
DFT-MD$^{b}$ & $P$, $U$ & 1000--20{,}000~K, $\rho \ge 0.5$ \\
Laboratory$^{c}$ & $P$ & 573--1200~K, $0.016 \le \rho \le 0.2$ \\
Classical simulations$^{d}$ & $P$ & 673--2573~K, $0.1 \le \rho \le 0.6$ \\
Virial coefficients$^{e}$ & $\zeta$, $P$ & 200--10{,}000~K, $\rho \le 0.15$
\\
QH anchor & $P$, $\Delta U$ & $T < 1000$~K or $\rho > \rho_{\rm DFT,max}$ \\
LJ fluid$^{f}$ & $\zeta$, $c_V$ & $T \ge 680$~K, $0.03 \le \rho \le 0.6$ \\
Second virial$^{g}$ & $\zeta$ & $T \gtrsim 700$~K, $\rho \le 0.03$ \\
\enddata
\tablecomments{Densities in g~cm$^{-3}$. QH stands for quasi-harmonic, and LJ for
Lennard-Jones. $\Delta U$ denotes energy differences along isochores.
$\rho_{\rm DFT,max}$ denotes the density of the densest DFT-MD isochore, and $\zeta$ the compressibility factor.
$^{a}$\citetalias{Setzmann1991} and \citetalias{Gao2023}.
$^{b}$\citetalias{Bethkenhagen2017}.
Rows c--f show only the methane fit, and row g shows only the ammonia fit.
$^{c}$\citet{Abdulagatov1996} and \citet{Seitz1996}, and the virial EOS of \citet{Hellmann2022}.
$^{d}$\citet{Zhang2007}, corrected for the stiffness of the potential.
$^{e}$\citet{Hellmann2008} and \citet{Hellmann2022}, joined to
\citetalias{Setzmann1991} at low temperature.
$^{f}$\citet{Thol2016}, with parameters fitted to the simulations of
\citet{Zhang2007}.
$^{g}$Lennard-Jones, fitted to that of \citetalias{Gao2023}.}
\end{deluxetable}

\subsection{\texorpdfstring{Phase transition blending and solid EOSs}{Phase transition blending and solid EOSs}}\label{sec:phases}\label{sec:coexistence}\label{sec:tables}

The fitted $F$ describes only the fluid, so we assemble the delivered $(P,T)$ tables from it
and the other EOSs of Table~\ref{tab:phases}, each used where it describes the phase best. 
The vapor and liquid come directly from \citetalias{Setzmann1991} and \citetalias{Gao2023} within their ranges, and the fitted
surface describes the fluid everywhere else. Where a reference fluid meets a solid, the tables take
the phase with the lower Gibbs energy, which reproduces the published melting and sublimation lines,
and at higher pressures they follow the published melting lines (Table~\ref{tab:phases}).

We join neighboring EOSs with two of the three methods that \citetalias{Haldemann2020}
used to assemble the AQUA tables for water (their Section~2.2). Method~1 applies where two EOSs
meet at a phase boundary and switches sharply from one to the other at that boundary. Each side then
stays thermodynamically consistent, and the jumps in $\rho$, $S$, and $U$ across the boundary are
the latent changes of the transition. Method~2 applies where two EOSs describe the same phase, so
that no physical boundary separates them and a sharp switch would leave a spurious jump. It blends
the two EOSs across a narrow band, where each of $\log\rho$, $S$, $U$, $c_V$, $(\partial
P/\partial\rho)_T$, and $(\partial P/\partial T)_\rho$ is
\begin{equation}\label{eq:blend}
    X = w\,X_1 + (1-w)\,X_2,
\end{equation}
where $X_1$ and $X_2$ are the values of the two EOSs, and every other quantity is recomputed
from the blended ones. The weight $w$ falls from 1 to 0 across the band. \citetalias{Haldemann2020}
let it vary linearly in $P$ or $T$, while we use the smoothstep $w = 1 - 3\xi^2 + 2\xi^3$, where
$\xi$ is the fractional position across the band in $T$ or $\log P$, so that the blended quantities
also meet each EOS with a continuous slope at the band edges. Blending these first and second
derivatives of the free energy, rather than the free energy itself, avoids new discontinuities in
$S$ and the heat capacity \citepalias[see Figure~1 of][]{Haldemann2020} at the cost of a
small thermodynamic inconsistency inside the bands (Section~\ref{sec:consistency}). We place each
band where the two EOSs agree best.

For solid methane below 300~K and 5~GPa, we use the EOS of \citet{Stringari2021}. For the other
solids, we fit quasi-harmonic free energies that follow the Debye--Einstein treatment of
molecular solids by \citet{Trusler2011, Trusler2012} and \citet{Xiao2021}, with a Vinet cold curve
and a simpler anharmonic term,
\begin{align}
    F_s(\rho,T) = &\;E_0 - TS_0 + u_{\rm V}(\rho) + F_{\rm D}(\rho,T) + F_{\rm E}(\rho,T) \nonumber\\
    &- R_s\,a\,T^2\left(\frac{\rho_0}{\rho}\right)^{m} + F_{\rm def}(T) + F_{\rm int}(T),
    \label{eq:Fsolid}
\end{align}
where $E_0$ and $S_0$ are constant offsets of energy and entropy, $u_{\rm V}$ is a Vinet cold curve
(Equation~\ref{eq:vinet}), $F_{\rm D}$ and $F_{\rm E}$ are Debye and Einstein terms for the three
translations and three librations of each molecule. The term with $a$ and $m$
absorbs anharmonic and rotational effects, $F_{\rm def}$ describes the orientational defects of
ammonia I, and $F_{\rm int}$ is $R_sT$ times the vibrational sum of $\alpha^0$
(Equation~\ref{eq:alpha0}), so that these modes cancel between solid and fluid. The offsets $E_0$
and $S_0$ tie each solid to a coexisting phase at a triple point or a solid--solid line, or,
for the methane solid, to the EOS of \citet{Stringari2021} where the two overlap, and
Appendix~\ref{app:solids} lists the data each fit reproduces.

\begin{figure*}[t!]
\centering
\includegraphics[width=\textwidth]{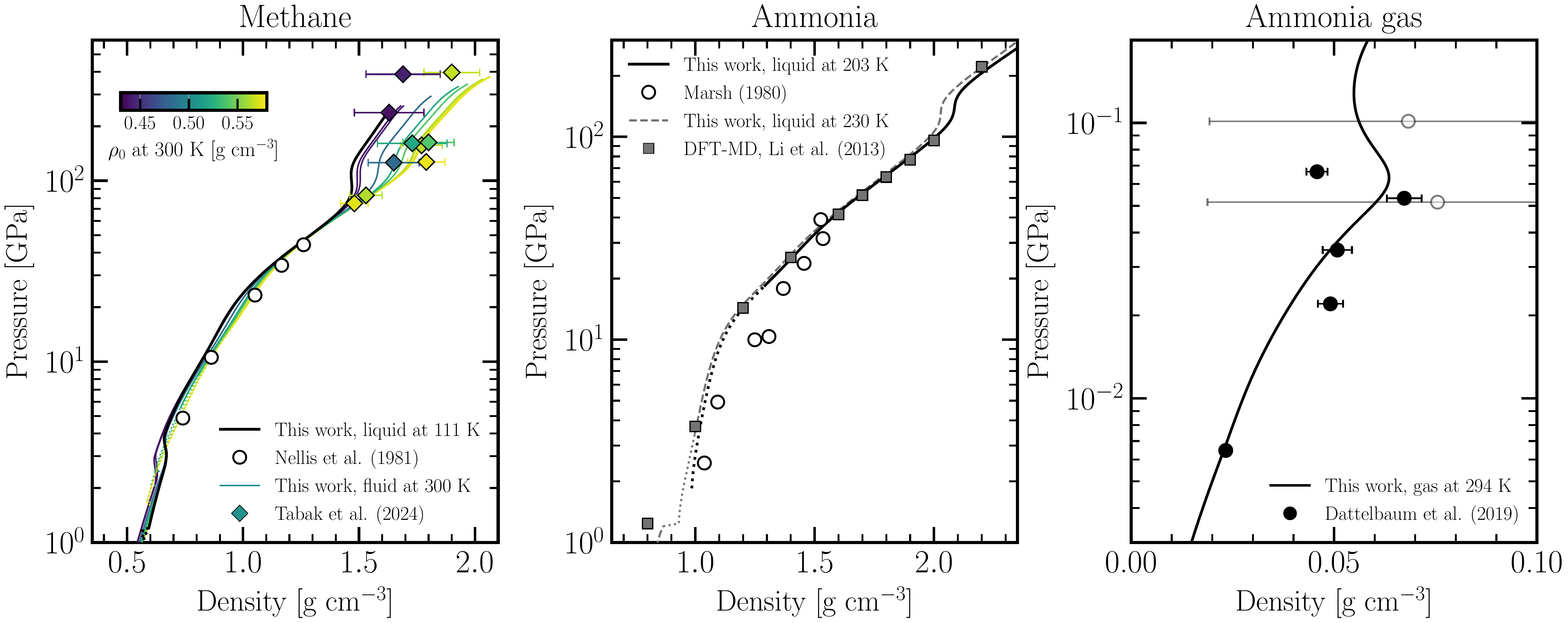}
\caption{Principal Hugoniots of the delivered tables (lines) against shock data and a DFT-MD
Hugoniot (symbols). The left panel shows methane from the liquid at 111~K, against the data of
\citet{Nellis1981}, and from the fluid precompressed at 300~K (color, initial density), against
the data of \citet{Tabak2024}. The center panel shows ammonia from the liquid at 203~K, against the
data compiled by \citet{Marsh1980}, and from the liquid at 230~K (dashed), against the DFT-MD
Hugoniot of \citet{Li2013}. The right panel shows ammonia gas from 294~K and
$4.8\times10^{-3}$~g~cm$^{-3}$, against the data of \citet{Dattelbaum2019}, where open circles mark
the two shots whose density uncertainty is comparable to the density itself. Dotted segments
continue a Hugoniot through the solid field of the tables with the fitted fluid surface. Above
20~GPa, the tables follow the data of both liquids to within 6\%,
although the shock data enter the fit only through bounds that keep each Hugoniot no farther
from them than in a base fit without them (Appendix~\ref{app:fit}).}
\label{fig:hugoniot}
\end{figure*}

\section{Results}\label{sec:results}

\subsection{\texorpdfstring{{Shock Hugoniots}}{Shock Hugoniots}}\label{sec:hugoniot}

\begin{figure*}[t!]
\centering
\includegraphics[width=\textwidth]{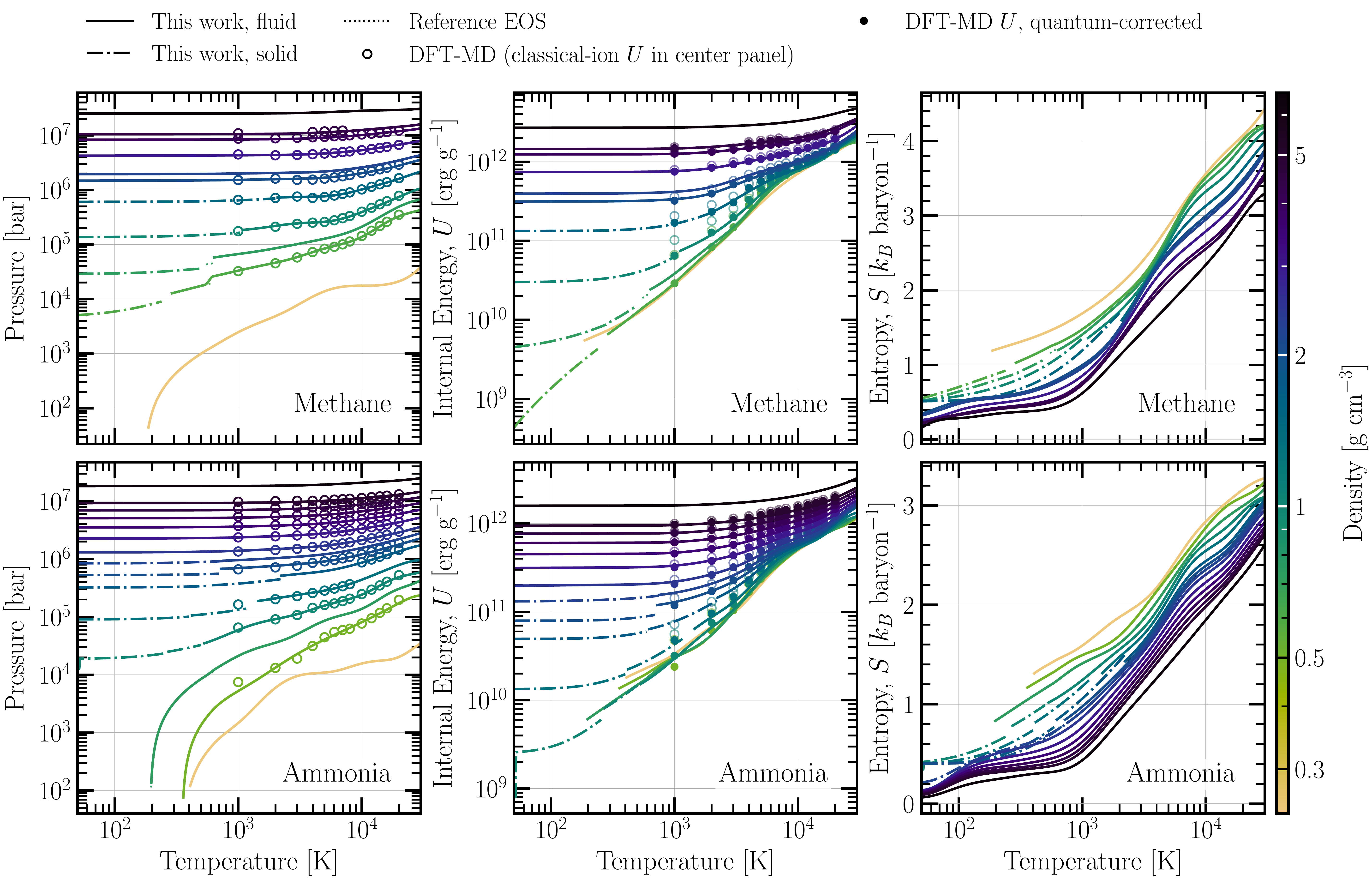}
\caption{Pressure (left), internal energy per unit mass (center), and entropy per unit mass (right)
of the delivered methane (top) and ammonia (bottom) tables against temperature, on isochores
from 0.25 to 6.7~g~cm$^{-3}$ (color). Solid lines show the fitted surface, dash-dotted lines show
the solid phases, and circles show the DFT-MD data of \citetalias{Bethkenhagen2017}. The reference
EOSs of \citetalias{Setzmann1991} and \citetalias{Gao2023} are shown in faint dotted
lines, only appearing between phases. In the center panels, open circles are the published
energies, which treat the intramolecular vibrations classically, and filled circles are the energies
with the Planck--Einstein correction of Section~\ref{sec:data}, which enter the fit. The dilute
isochores end where they enter the vapor--liquid dome, below the critical temperature of each
species, and the dense isochores break at melting.}
\label{fig:derivs}
\end{figure*}

Shock compression tests the tables against data that are not fitted directly. The
Rankine--Hugoniot condition, $U - U_0 = \frac{1}{2}(P + P_0)(1/\rho_0 - 1/\rho)$, ties the pressure,
density, and internal energy of each shocked state to those of an initial state ($P_0$, $\rho_0$,
$U_0$). We solve it with the delivered tables, starting from the initial state of each experiment. Where a
Hugoniot enters the solid field of the tables, we continue it with the fitted fluid surface and
treat the shocked fluid as metastable. Figure~\ref{fig:hugoniot} compares the resulting principal
Hugoniots with shock data for liquid methane \citep{Nellis1981}, methane precompressed in
diamond-anvil cells \citep{Tabak2024}, liquid ammonia \citep{Marsh1980}, and ammonia gas
\citep{Dattelbaum2019}, and with the DFT-MD Hugoniot of liquid ammonia \citep{Li2013}.

Above 20~GPa, the tables reproduce both shocked liquids to within 6\%. They
also match eight of the ten precompressed methane shots of \citet{Tabak2024} to within $1\sigma$,
including the shots at 80--150~GPa, whose change in Hugoniot slope these authors attribute to
dissociation.
The other two shots, at 388 and 397~GPa, lie on Hugoniots that heat beyond 30{,}000~K, the
upper edge of the tables, below these pressures. The tables follow the DFT-MD Hugoniot of \citet{Li2013} to within 2\%
in density from 4 to 220~GPa.

The largest offsets lie below 20~GPa, where the shocked states fall in the gap between the
reference and DFT-MD data or in the solid field of the tables. There the tables underestimate the
density of shocked liquid methane by 7\% at 4.9~GPa and 770~K. They underestimate that of liquid
ammonia by 11 and 14\% at two states near 10~GPa and 960~K, although these two measurements differ
from each other by 5\% at nearly the same pressure. The tables are 16\% denser than the lowest state
of \citet{Li2013}, at 1.2~GPa and 250~K, which lies in the solid field where the fitted fluid
surface has no data to follow. For ammonia gas, the tables reproduce the weakest shot of
\citet{Dattelbaum2019} to within 2\%, while the stronger shots differ by up to 38\%.
\citet{Dattelbaum2019} predict that ammonia dissociates into N$_2$ and H$_2$ along this Hugoniot,
although they find that the spread of their shots cannot confirm it. The tables omit this
dissociation (Section~\ref{sec:data}).

\begin{figure*}[t!]
\centering
\includegraphics[width=\textwidth]{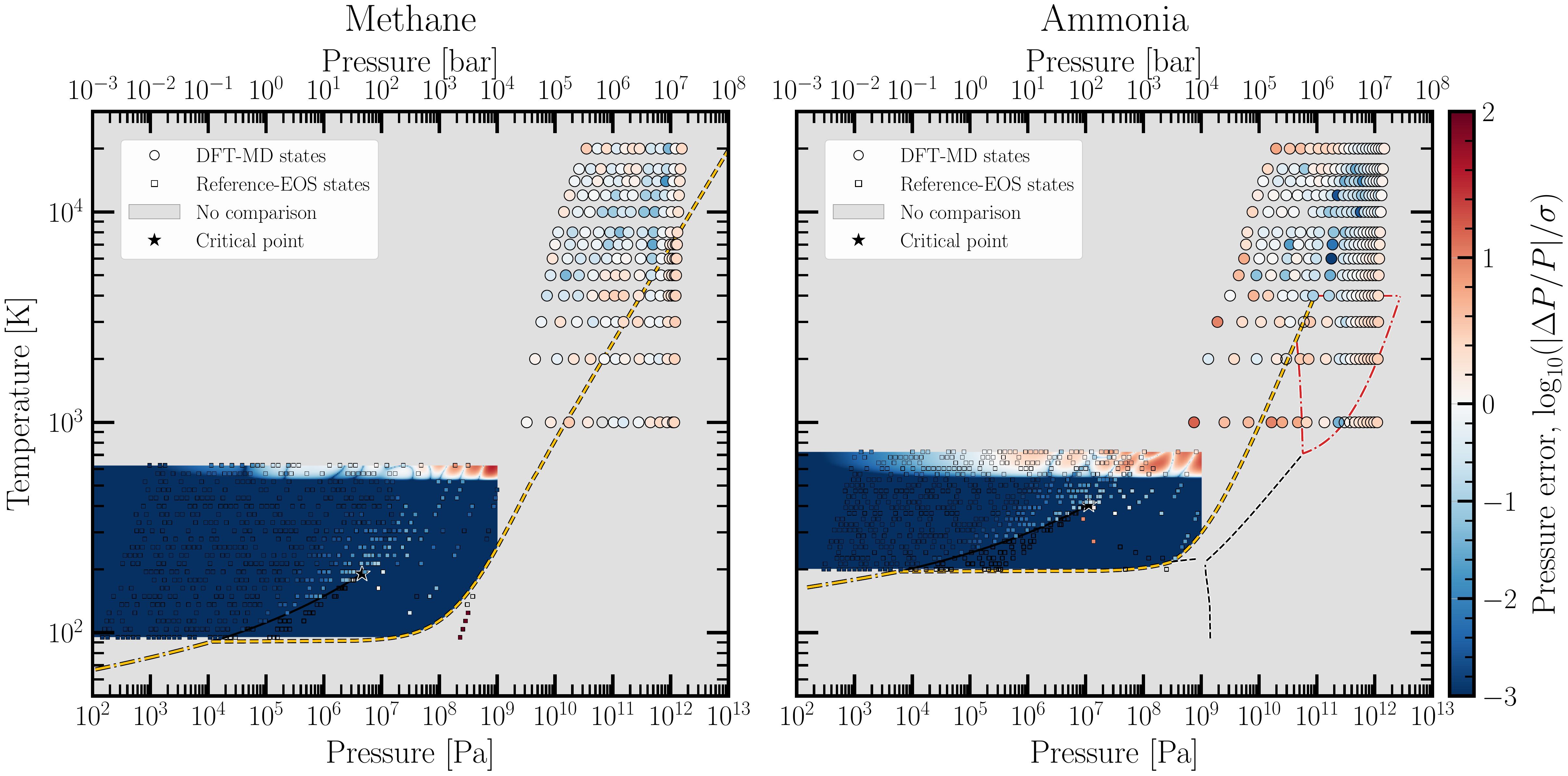}
\caption{
Pressure error of the delivered tables (color) for methane (left) and ammonia (right), at the density and temperature of the DFT and reference EOS tables. The fit assigns an uncertainty $\sigma$ of 2\% to each DFT-MD data class and 0.2\% to the reference pressures, so white marks an error of 1$\sigma$. Circles are
the DFT-MD states of \citetalias{Bethkenhagen2017} and squares the reference states sampled within
the range of \citetalias{Setzmann1991} and \citetalias{Gao2023}. 
The background shows the same error at every fluid node of the tables in that range, against the
reference equation at the tabulated density and with the reference $\sigma$. Gray marks nodes with
no comparison, outside that range or in a solid phase. The lines are as in
Figure~\ref{fig:phases_cov}.
Compared with the DFT-MD data, the largest errors occur on the lowest isochores at 1000~K, near the gap between the two data sets.
Errors also grow at the top of the reference range, where the tables blend into the fitted
surface (Section~\ref{sec:phases}), since on both sides of the gap one set of coefficients must
match two data sets only a few hundred kelvin apart.}
\label{fig:errors}
\end{figure*}

\subsection{Agreement with simulations and measurements}\label{sec:agreement}

\begin{figure*}[t!]
\centering
\includegraphics[width=\textwidth]{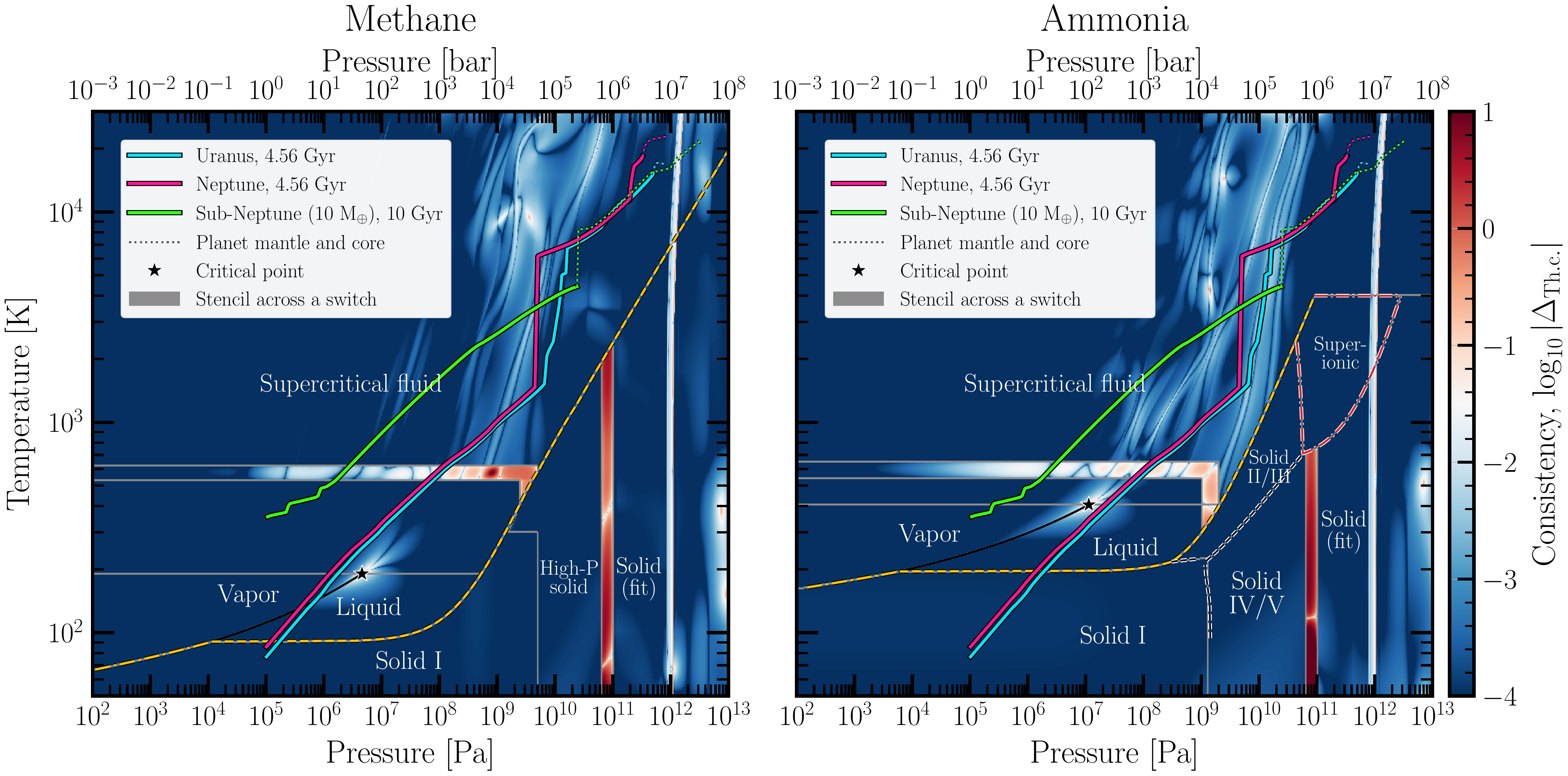}
\caption{The consistency measure $\Delta_{\rm Th.c.}$ (Equation~\ref{eq:thc}) of the delivered
tables, for methane (left) and ammonia (right), from central differences of the tabulated density and
entropy. Gray marks nodes whose central differences straddle a switch between EOSs or
phases. White labels name the
phases, and the lines, including the Uranus, Neptune, and sub-Neptune profiles, are as in
Figure~\ref{fig:phases_cov}.
The Method~2 bands stand out, as expected for blends of EOSs that disagree, while none of the boundaries between the data classes of the fitted surface appear.}
\label{fig:phases_thc}
\end{figure*}

Figure~\ref{fig:derivs} shows the pressure, specific internal energy,
and specific entropy of the delivered tables on isochores from 0.25 to 6.7~g~cm$^{-3}$, which span the
DFT-MD data.
Appendix~\ref{app:derivs} shows the heat capacity, the adiabatic gradient, and the stiffness $\chi_\rho$, the logarithmic derivative of pressure with respect to density at constant temperature.
A single $F$
passes through the laboratory reference equations below $\sim$700~K and through the DFT-MD
states above 1000~K, and it continues smoothly across the gap between them. Figure~\ref{fig:errors} shows
the errors against the pressures of the DFT and reference EOSs. The median error is 1.6\% for
both species.
Against the reference equations, the fitted surface has a median pressure
error of 0.03\% for methane and 0.08\% for ammonia.
The largest errors occur near the gap.
The worst methane DFT-MD state is off by 7\% at 1.0~g~cm$^{-3}$ and 1000~K, while the fit
underestimates the pressure on the lowest ammonia DFT-MD isochore by up to 30\% at
0.5~g~cm$^{-3}$ and 1000~K.
In those regions, the same coefficients must also match the reference data
a few hundred kelvin below.

Between 0.03~g~cm$^{-3}$ and the lowest DFT-MD isochores, the methane surface reproduces
the corrected classical simulations to a median of 3.3\,$\sigma$, the
measurements of \citet{Abdulagatov1996} and \citet{Seitz1996} to about 1\,$\sigma$ in density,
and the virial EOS of \citet{Hellmann2022} to 1.6\% in pressure, and its second virial
coefficient lies within 9~cm$^3$~mol$^{-1}$ of the ab initio value at 700--5000~K. The
classical simulations of \citet{Belonoshko1991} and \citet{Duan1992b} and the measurements of
\citet{Shmonov1993}, which do not enter the fit, differ from it by medians of 4.5, 3.5, and 1.4\%
in density, respectively. Because the floor on $(\partial P/\partial T)_\rho$, the anchor
energies, and the penalties of Appendix~\ref{app:fit} limit the shift of Section~\ref{sec:form},
the compressibility factor still exceeds the virial series by 17\% at 0.07~g~cm$^{-3}$ and
3000~K, and lies 7--14\% below it in the hot, dilute gas at 0.01--0.03~g~cm$^{-3}$ and
10{,}000~K, far from the planet profiles of Figure~\ref{fig:phases_cov}.
No data enter the ammonia fit in this region. Its surface agrees with the isochores of
\citet{Pimputkar2016} and \citet{Steigerwald2024} to 0.2\% and 2.5--3.5\% in density, but at
0.15--0.35~g~cm$^{-3}$ and 2000--3000~K its compressibility factor exceeds that of our
Monte Carlo simulations of the force field of \citet{Eckl2008}, corrected for the stiffness of
the potential (Appendix~\ref{app:fit}), by 28--86\%, and at 725--1500~K its second virial
coefficient exceeds that of the force field by 50--94~cm$^3$~mol$^{-1}$.

\subsection{Thermodynamic consistency and stability}\label{sec:consistency}

Figure~\ref{fig:phases_thc} tests the tables the way \citetalias{Haldemann2020} tested the thermodynamic consistency of
their water EOS, through the Maxwell relation of the Gibbs energy,
\begin{equation}\label{eq:thc}
    \Delta_{\rm Th.c.} \equiv 1 - \frac{\rho^2\,(\partial S/\partial P)_T}{(\partial\rho/\partial
    T)_P},
\end{equation}
which vanishes for a consistent EOS. We take both derivatives by central differences of the
tabulated $\rho$ and $S$, as a code reading the tables would. Table~\ref{tab:thc} lists the
median of $|\Delta_{\rm Th.c.}|$ in each region of the tables.
None of the boundaries between the data
classes of the fitted surface in Figure~\ref{fig:phases_cov} appears in
Figure~\ref{fig:phases_thc}, as expected for a single free energy. In the fitted surface, a narrow
band near 1~TPa (10~Mbar) marks densities within 15\% of the densest DFT isochore, where the
cold curve begins to relax toward the free-electron limit (Appendix~\ref{app:fit}) and the
tabulated density changes steeply.
The Method~2 bands stand out between the reference and fitted fluids, especially where the solids meet the fitted surface at 63--100~GPa (Table~\ref{tab:thc}), as expected for blends of EOSs that disagree.

\begin{deluxetable}{lcc}
\tablewidth{0pt}
\tabletypesize{\footnotesize}
\tablecaption{Median $\log_{10}|\Delta_{\rm Th.c.}|$ of the delivered tables by region.\label{tab:thc}}
\tablehead{\colhead{Region} & \colhead{Methane} & \colhead{Ammonia}}
\startdata
Reference EOS & $-5.9$ & $-5.1$ \\
Solids & $-4.1$ & $-4.0$ \\
Fitted surface & $-4.6$ & $-4.7$ \\
Method~2 band, reference--fit & $-2.5$ & $-2.2$ \\
Method~2 band, solid--fit & $0.1$ & $0.6$ \\
\hline
All regions & $-4.5$ & $-4.4$ \\
\enddata
\tablecomments{
The medians leave out the nodes whose central differences straddle a switch between EOSs or
phases.%
}
\end{deluxetable}

\subsection{\texorpdfstring{Tables of the fitted surface \& assembled tables}{Tables of the fitted surface and assembled tables}}\label{sec:res_tables}

The $601\times601$ tables of the fitted surface, which give the fitted fluid at every
node outside the reference region, including where the delivered tables use the solids
(Appendix~\ref{app:fit}),
can be read by linear interpolation, so we test them by interpolating $\log_{10}\rho$ halfway
between nodes and evaluating the exact surface at the interpolated density. The 99th percentile of
the resulting pressure error
$|\Delta\ln P|$ is $3\times10^{-4}$--$3\times10^{-3}$ across the pressure range for both species. Figure~\ref{fig:errors} maps the pressure error of the delivered tables against both data
sets, in units of the uncertainty that the fit assigns to each, 2\% for the DFT-MD pressures and
0.2\% for the reference pressures. The tables match the DFT-MD data as in
Section~\ref{sec:agreement}, and where they use the reference equations they reproduce them to a
median of about $10^{-6}$ in pressure. Of the methane and ammonia reference states, 95\% agree to
within 0.04\% and 0.5\%, respectively, and the larger ammonia errors lie in the blend band
and above
653~K, where the tables use the fitted surface. Appendix~\ref{app:tables} lists a sample of the
tables.

The values of $U$, $S$, $c_V$, $c_P$, and $(\partial P/\partial\rho)_T$ are positive at every node,
and $S$ rises with $T$ at fixed pressure everywhere except at fewer than 0.02\% of the nodes, nearly
all on the melting line above the range of the reference equations, where the fitted fluid carries
less entropy than the solid. Against the reference fluids, the minimum-Gibbs switch of
Section~\ref{sec:phases} reproduces the melting points of \citet{Cheng1975},
\citetalias{Setzmann1991}, \citet{Ninet2008}, and \citetalias{Gao2023} and the published sublimation lines,
with methane sublimation pressures 2--6\% below those of \citet{FraySchmitt2009} and inside the
spread of other measurements \citep{Armstrong1955, Cacciani2019, Grundy2024}. Against the fitted
surface, the switch misses the published melting lines at high pressure, where the Gibbs
energies of the solid and the fitted fluid at the published melting temperature differ by up to
$2.9\,R_sT$ for methane above 5~GPa and $1.8\,R_sT$ for ammonia above 10~GPa, since the
surface
reproduces the DFT-MD energies only to a median of $1.0\,R_sT$ (methane) and
$1.7\,R_sT$ (ammonia) and no data fix its absolute entropy. We therefore
keep the published melting lines above the range of the reference equations.

\subsection{Isentropes and phase boundaries}\label{sec:isentropes}

\begin{figure}[t!]
\centering
\includegraphics[width=\columnwidth]{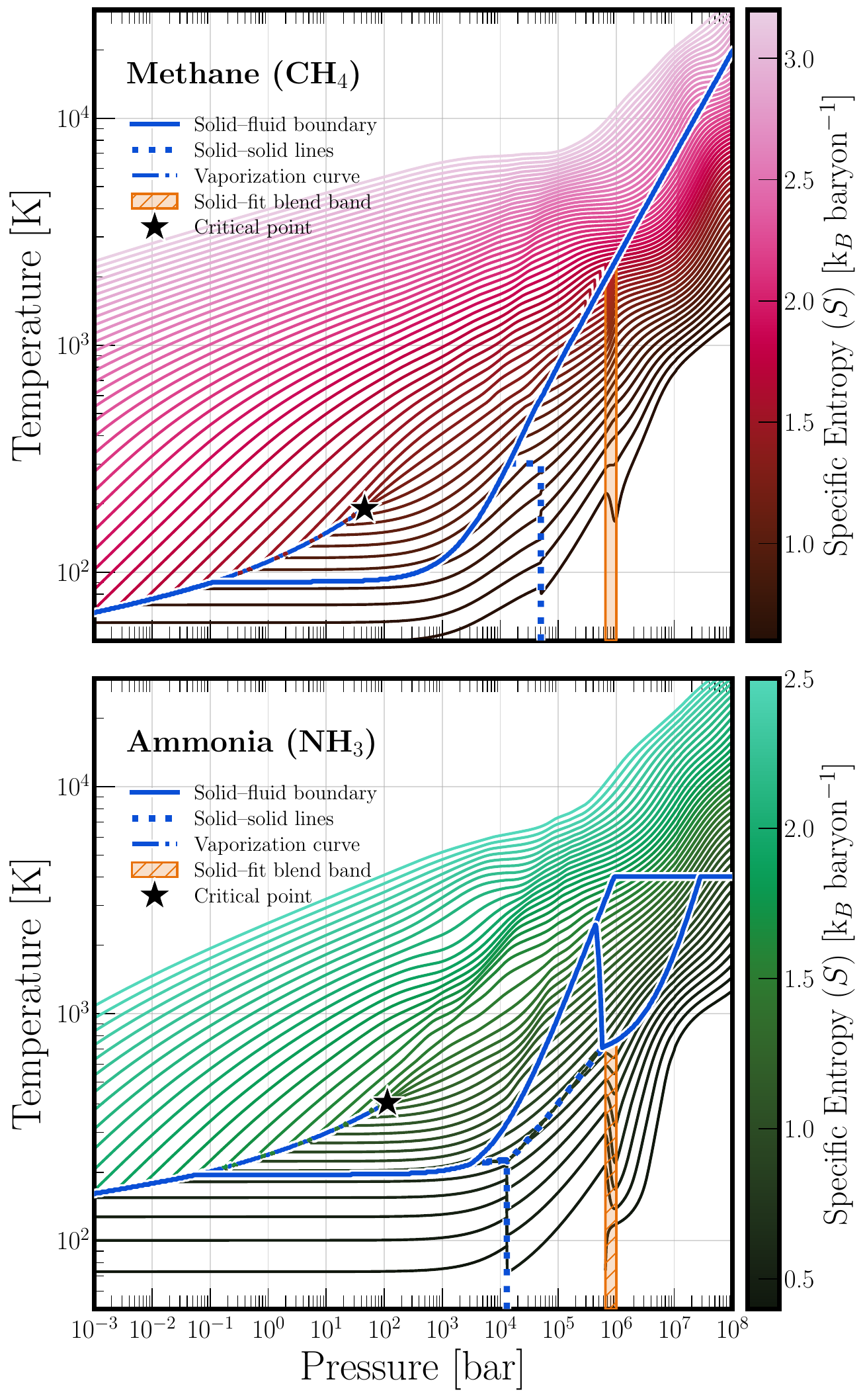}
\caption{Isentropes of the delivered methane (top) and ammonia (bottom) tables. Solid blue lines mark the boundary between the solids and the
fluid, which for ammonia outlines the superionic phase. Dotted blue lines mark the boundaries between
the solid EOSs, dash-dotted blue lines the vaporization curve, and stars the critical points of
\citetalias{Setzmann1991} and \citetalias{Gao2023}. Hatched orange regions mark the bands at
0.63--1~Mbar where the solids are blended into the fitted surface (Figure~\ref{fig:phases_thc}).
The isentropes cool with increasing pressure only where they enter a solid above about 0.1~Mbar
methane) and 0.05~Mbar (ammonia), where the fitted fluid carries less entropy than the solid at
the adopted melting line, inside the hatched bands, and across the transitions from solid~I.
Above the melting lines, every isentrope warms monotonically with pressure.}
\label{fig:isentropes}
\end{figure}

Convective regions inside planets are often approximated to be adiabatic, or isentropic. Isentropic temperature profiles are therefore crucial for planetary interiors. In Figure~\ref{fig:isentropes}, we show families of isentropes covering the temperatures and pressures expected for planets. Aside from phase transition blending regions and the
blend bands, every isentrope warms with increasing pressure. Where an isentrope enters a solid above about
0.1~Mbar for methane and 0.05~Mbar for ammonia, however, it cools by up to 17\% instead of
following the adopted melting line, since the fitted fluid there carries less entropy than the
solid. Isentropes below about 700~K also cool inside the bands at 0.63--1~Mbar where the solids are
blended into the fitted surface, by up to 25\% for methane and 43\% for ammonia, which are the red vertical
bands shown in Figure~\ref{fig:phases_thc}, and across the transitions from solid~I near
0.013~Mbar (ammonia) and 0.05~Mbar (methane). The planet profiles of Figure~\ref{fig:phases_cov}
cross the solids only below 20~bar, where the fluid carries more entropy than the solid.

\subsection{Mass--radius relations}\label{sec:mr}

\begin{figure}[t!]
\centering
\includegraphics[width=\columnwidth]{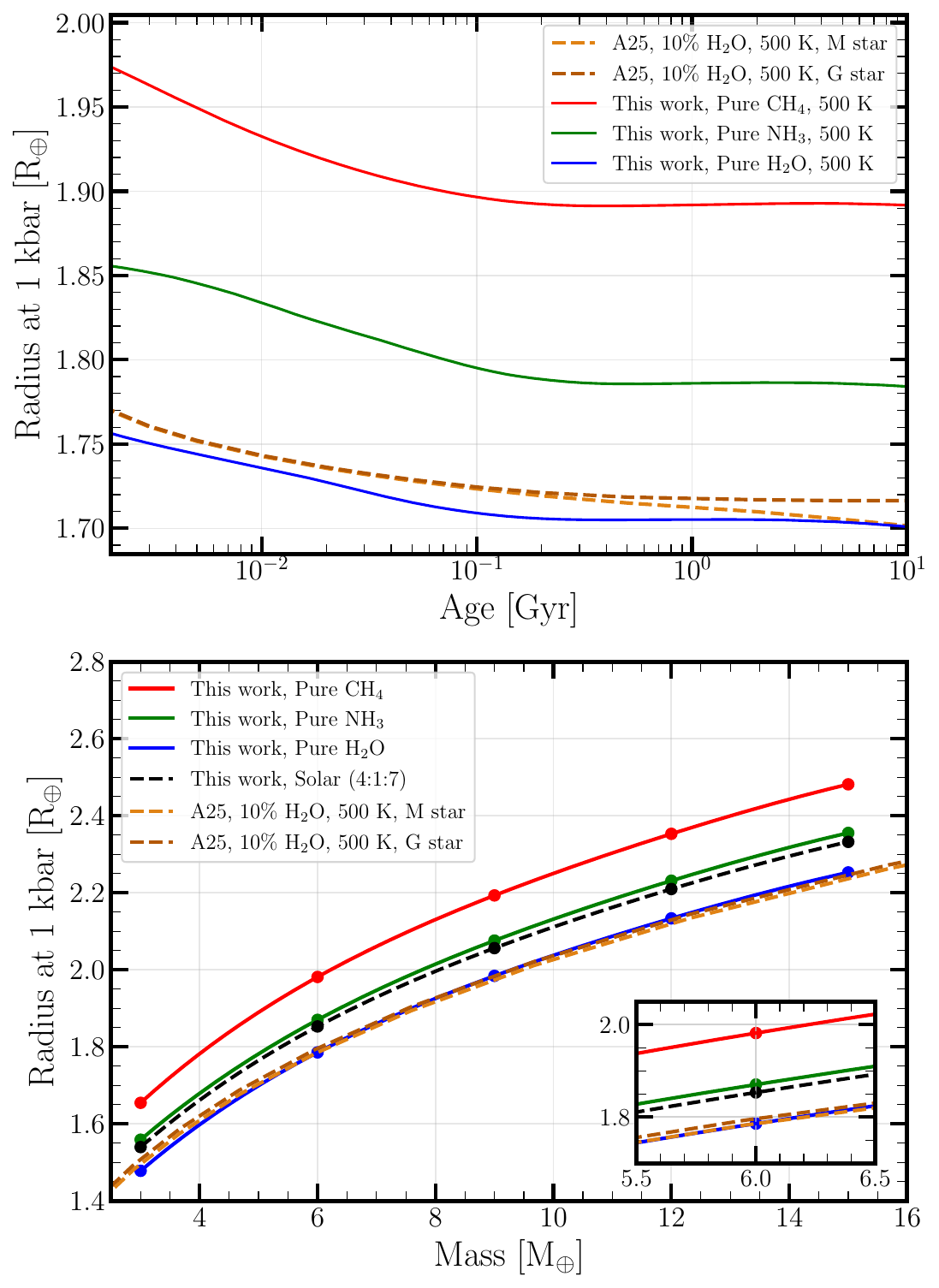}
\caption{
Radius evolution (top) and examples of mass--radius relations (bottom) at pure heavy-element mass fractions ($Z=1.0$), an equilibrium temperature of 500~K, and a core-mass fraction of 90\%. Radii are reported at 1~kbar, the pressure at which the modeled atmosphere connects to the interior, providing a consistent basis for comparison to A25. The top panel shows the radius evolution of a 5~M$_{\oplus}$ sub-Neptune compared to the radius evolution of water-world models of \citet{Aguichine2025a}. The red, green, and blue lines correspond to our pure CH$_4$, NH$_3$, and H$_2$O EOSs, respectively, and the orange and brown dashed lines correspond to A25. The bottom panel shows the mass--radius relation at 5 Gyr for an array of sub-Neptunes at pure ice fractions. The pure envelope methane structures show a radius $\sim$10\% larger than that of pure-water models.}
\label{fig:mr}
\end{figure}

The choice of ice used to model a planet's interior heavy-element content affects both cooling rates and radii at late ages. The wide thermodynamic range covered by the AQUA tables from \citetalias{Haldemann2020} has made them ubiquitous in planetary interior modeling. The lower molecular masses of ammonia and methane, compared with water, can affect sub-Neptune radii \citep[e.g.,][]{Helled2015}. 

Figure~\ref{fig:mr} shows the radius evolution and mass--radius relation for sub-Neptunes with pure water, ammonia, and methane. We report radii at 1~kbar, which provides a consistent comparison to the pure-H$_2$O steam worlds of \citet[][A25]{Aguichine2025a}. The published transit radii in A25 are defined at a different pressure, so we use their 1~kbar radius, where the modeled atmosphere connects to the interior, to compare radii directly. The top panel in Figure~\ref{fig:mr} shows the evolution of a 5~M$_{\oplus}$ planet compared with A25 around different stellar types. Our pure-water model contracts by 1.9\% from 10 Myr to 5 Gyr (1.736 to 1.704 R$_{\oplus}$), comparable to the A25 M-star, 10\% H$_2$O model, which contracts by 2.1\% (1.743 to 1.705 R$_{\oplus}$). At 5 Gyr, our radius is 0.1\% smaller than that of A25, and the two agree at 10 Gyr. The bottom panel shows a mass--radius relation at 5 Gyr for our model cases and A25. We note a $\sim$10\% difference between the radii of pure water and pure methane at 5 Gyr. We calculated these models at an equilibrium temperature of 500~K, using the gray-atmosphere models analytically described in Equations~50 and 51 of \citet{Tejada2026b} and derived by \citet{Guillot2010}.\footnote{We use a gray-atmosphere model here since we are only interested in differences in radii among the pure ice compositions. The non-gray atmosphere models of \citet{Ohno2023} do not extend to metallicities past 100 times the solar value.}

\section{\texorpdfstring{Discussion \& Conclusion}{Discussion and Conclusion}}
\label{sec:discussion}\label{sec:conclusion}

Solar System planets and exoplanets may harbor substantial amounts of methane, ammonia, and water, spanning wide ranges of temperatures and pressures. The previously available EOSs of methane and ammonia each cover only
part of this range, since the reference equations \citepalias{Setzmann1991, Gao2023} describe the
cool fluid and the DFT-MD simulations of \citetalias{Bethkenhagen2017} describe the hot, dense fluid
(Section~\ref{sec:why}).
Recently, \citet{Amoros2026b} compiled a methane EOS, CH$_4$-REOS.1, from 60 to
20{,}000~K that joins DFT-MD data to the Sesame table 5550 \citep{Lyon1992} and to an ideal gas of structureless molecules by interpolating the
pressure and internal energy along isotherms, with the entropy from thermodynamic integration. Its
fluid below 500~K is an ideal gas, which, as the authors note, misses the liquid and solid phases at
pressures above a few hundred bars.
Due in part to this limited coverage, interior models have mostly
represented the ices of these planets with water, for which the AQUA tables \citepalias{Haldemann2020}
provide a comprehensive EOS. In this work, we provide tables of methane and ammonia that extend
from 1~mbar to 100~Mbar and from 50 to 30{,}000~K. For each species, the tables join the reference
equations and EOSs of the solids to a single Helmholtz free energy fitted to both data sets,
and for methane also to the laboratory measurements, classical simulations, and virial
coefficients between them, under the constraints of thermodynamic stability (Table~\ref{tab:phases}). Like the
AQUA tables, they
include the phase transitions and can be combined with an EOS of water to model the interiors of
Uranus, Neptune, and sub-Neptune exoplanets.

In particular, the ice-to-rock ratios of Uranus and Neptune have so far been inferred with
combinations of water and rock \citep{Morf2024, Morf2025}, with only limited
exploration of methane and ammonia \citetext{\citealp{Hubbard1991};
\citetalias{Bethkenhagen2017}; \citetalias{Tejada2025b}}.
Yet methane is enriched well above the solar value in the atmospheres of both planets
\citep{Karkoschka2011, Sromovsky2011}, while their deep ammonia abundances lie within a few times
the solar value \citep{Molter2021, Tollefson2021}.
In Figure~\ref{fig:phases_cov}, the profiles of both planets begin in the solid near 1~bar, cross
the reference fluid, and reach the DFT-MD states across the gap between the two data sets.
Since ammonia melts at higher temperatures than methane, with triple points at 195.5 and
90.7~K, respectively, the profiles leave solid methane by $\sim$1.5~bar but remain in solid ammonia
to $\sim$10--20~bar. Modeling
either planet from its outer layers to its deep interior therefore requires the solids and a fluid
EOS that stays thermodynamically consistent across this gap. With these tables, interior and
evolution models of Uranus and Neptune can include methane and ammonia alongside water and rock,
and test how the inferred ice-to-rock ratios, and thus whether these planets are ice or rock
giants \citep{Teanby2020,Morf2025,Young2026}, depend on the composition of the ices.

Current interpretations of sub-Neptunes also rest largely on interiors of rock, water, and
hydrogen.
\citet{Luque2022} identified a population of water-rich planets around M dwarfs that density alone
separates from rocky ones. \citet{Madhusudhan2021} proposed that sub-Neptunes with radii of up to
2.6~$R_\oplus$ at 10~$M_\oplus$ could be Hycean worlds, with water-rich interiors and oceans beneath
H$_2$-rich atmospheres. Both interpretations represent these planets as water-ice worlds. As shown
in Figure~\ref{fig:mr}, methane-rich sub-Neptunes are $\sim$10\% larger than water-rich ones of the
same mass, so the composition of the ices becomes another axis in the interpretation of
sub-Neptune radii. \citet{Helled2015} found that the masses and radii of several
sub-Neptunes, such as GJ~1214~b and GJ~3470~b, are consistent with methane-rich interiors,
and
emphasized the challenge of uniquely inferring planetary composition from mass and radius. The
models of Figure~\ref{fig:mr} take one of the next steps they identified, with evolved
temperature profiles in place of isotherms, and compare methane with ammonia and water. In the atmosphere
of K2-18~b, for example,
\citet{Madhusudhan2023} detected methane at a mixing ratio of $\sim$1\% but not ammonia and
read this as a sign of a water ocean, while others have proposed a magma ocean \citep{Shorttle2024}
or a gas-rich interior \citep{Wogan2024}. As for Uranus and Neptune,
interior models that include
methane and ammonia alongside water could test these interpretations against both the radius and
the atmospheric abundances of these species.

The planet profiles of Figure~\ref{fig:phases_cov} show where new data would improve these tables
most.
The planet profiles cross the densities between 0.03~g~cm$^{-3}$ and the lowest DFT-MD
isochores at 0.02--7~GPa and 600--3700~K. In this range the methane fit rests on classical
simulations of a rigid and intact molecule and on a Lennard-Jones model above 2500~K
(Appendix~\ref{app:fit}), while no data enter the ammonia fit (Section~\ref{sec:agreement}).
Wide-range model EOSs span the nodes that
Figure~\ref{fig:phases_cov} labels unconstrained (Section~\ref{sec:why}). The part of the Sesame
table 5550 of methane \citep{Lyon1992} used in CH$_4$-REOS.1 \citep{Amoros2026b} covers 29\% of
these methane nodes, and the Sesame table 5520 of ammonia extends only to 0.765~g~cm$^{-3}$
\citep{Swift2011}, but such models rest on data at lower temperatures or at shock densities.
DFT-MD simulations at these densities, or shock experiments on gaseous or precompressed samples,
could constrain this fluid for both kinds of planets.
Below 1000~K at the DFT-MD densities, where the ammonia profiles of both ice giants lie at
0.3--1~GPa, density measurements in resistively heated diamond-anvil cells
\citep[e.g.,][]{Ninet2008} could replace the quasi-harmonic anchor. Finally, free energies from
thermodynamic integration of DFT-MD simulations would fix the absolute entropy of the hot, dense
fluid and allow the tables to predict the melting lines that they now adopt
(Section~\ref{sec:res_tables}), so that isentropes would follow these lines instead of
cooling across them (Figure~\ref{fig:isentropes}).

The interiors of Uranus and Neptune may have the right conditions for diamond formation and precipitation.
\citet{Ross1981} proposed that methane decomposes in the mantles of the ice giants and that its
carbon sinks as diamond, and diamond has since formed from methane and other hydrocarbons in
laser-heated diamond-anvil cells and in shock and X-ray heating experiments \citep{Benedetti1999,
Kraus2017, Frost2024}. Whether this diamond rain occurs in the ice giants remains an active area of study. Diamond formation is thermodynamically favorable at any carbon fraction only above
about 200~GPa and below about 3000--3500~K, conditions more likely in Neptune than in Uranus
\citep{Cheng2023}, and simulations of
the mixed ices find instead a hydrogen-depleted carbon--nitrogen--hydrogen fluid beneath a
water-rich layer \citep{Militzer2024b}. Models of either process require the EOS of the
methane-rich fluid, which our tables provide for intact molecules.

Planets beyond the ice line may harbor a great variety of ice combinations that could trace their
formation conditions, histories, and environments. Further understanding of how sub-Neptune radii
depend on these ice combinations may add to or change current interpretations of their radii and
atmospheric observations.
Combining our tables of the pure ices with hydrogen through the volume addition law assumes
that the ices mix with hydrogen in all proportions, although hydrogen and water may separate as
planets cool, including in the outer envelopes of Uranus and Neptune \citep{Bailey2021,
CanoAmoros2024, Howard2025, Amoros2026b}, and first-principles calculations of their miscibility do
not yet agree \citep{Soubiran2015, Bergermann2024, Gupta2025b}. \citet{Gupta2026} recently found
that ammonia and hydrogen also separate below a critical temperature that rises from 500~K at
0.1~GPa to 2000~K near 30~GPa, so that ammonia may be raining out of Uranus and Neptune today.
Future first-principles calculations of ice EOS mixtures with rock and hydrogen will increasingly aid
our general understanding of Uranus, Neptune, and sub-Neptune exoplanets.

\section*{Data Availability}

The delivered $(P,T)$ tables of methane and ammonia, the tables of their fitted surfaces, the coefficients of each fitted Helmholtz free energy with $\Delta u$ and the parameters of
its cold curve, and, for methane, its virial damping and shift weight, and the parameters of the quasi-harmonic
solids are available on
Zenodo upon the acceptance of this manuscript for publication.\footnote{
\url{https://doi.org/10.5281/zenodo.23748661}} A README file describes the grids,
the fields and their units, the energy and entropy offsets, and table instructions.

\section*{Acknowledgements}

This work benefited from the 2026 Exoplanet Summer Program in the Other Worlds Laboratory (OWL) at the University of California, Santa Cruz, a program partially supported by NASA funding.
Special thanks to Artem Aguichine for useful conversations during the OWL summer program, which first inspired this paper's direction, and to Mandy Bethkenhagen for providing her DFT-MD equations of state for ammonia and methane, which are central to this work. We thank Marina Cano Amoros and Nadine Nettelmann for supplying the tables of their recent
methane EOS, CH$_4$-REOS.1, for comparison purposes. R.T.A. thanks Adam Burrows for useful discussions on thermodynamics and the utility of the Helmholtz free energy, on which this paper relies. R.T.A. is supported by the University of California President's Postdoctoral Fellowship. J.J.F. acknowledges support from NASA
XRP grant 80NSSC24K0691. R.T.A. acknowledges the use of Claude Opus 5.5 and Fable 5.2 (Anthropic) in assistance with this work, including code development and refinement, literature searches, and data extraction, all under the direction and review of the authors. R.T.A. has verified every numerical result, every implemented numerical method, and every citation.

\appendix
\renewcommand{\theHequation}{\Alph{section}\arabic{equation}}

\section{Details of the fit and the tables}\label{app:fit}

\subsection{Basis}

The excess of Equation~\ref{eq:aexc} is written in the scaled coordinates
\begin{equation}\label{eq:xy}
    x = 2\,\frac{\ln(\rho/\rho_{\rm lo})}{\ln(\rho_{\rm hi}/\rho_{\rm lo})} - 1, \qquad
    y = 2\,\frac{\ln(T/T_{\rm lo})}{\ln(T_{\rm hi}/T_{\rm lo})} - 1,
\end{equation}
which map the fitting domain, from $\rho_{\rm lo} = 10^{-3}$ to $\rho_{\rm hi} = 60$~g~cm$^{-3}$ and
from $T_{\rm lo} = 50$ to $T_{\rm hi} = 30{,}000$~K, onto $[-1,1]$. Its four spline parts
for methane, and the first and third for ammonia, are fourth-degree B-splines \citep{deBoor1978},
\begin{align}
    A(y) &= \sum_{j=1}^{13} a_j\,B_j(y), \label{eq:A}\\
    A_2(y) &= \sum_{j=1}^{13} a'_j\,B_j(y), \label{eq:A2}\\
    \Psi(x,y) &= \sum_{i=1}^{20}\sum_{j=1}^{13} c_{ij}\,B_i(x)\,B_j(y), \label{eq:psi}\\
    f(\ln T) &= \sum_{k=1}^{9} b_k\,B_k(\ln T), \label{eq:fshift}
\end{align}
where the $B_i$ and $B_j$ sit on clamped knots that divide $x$ into 16 intervals and $y$ into
9, and the $B_k$ on clamped knots in $\ln T$ from 1000 to 40{,}000~K without the first three, so
that $f$, $f'$, and $f''$ vanish at 1000~K. These 295 coefficients $\boldsymbol\theta$ describe
methane, and the 273 without $a'_j$ and $b_k$ describe ammonia. The damping density of $A_2$ is
$\delta_v = 0.1$ (0.016~g~cm$^{-3}$). The shift weight is $g = S_3(t)$, the smoothstep of order
three, with $t = \ln(\rho/\rho_a)/\ln(\rho_b/\rho_a)$, $\rho_a = 0.02$~g~cm$^{-3}$, and $\rho_b =
0.6$~g~cm$^{-3}$, the lowest DFT-MD isochore, and $g = 1 - S_3$ on a second ramp from 4.5 to
12~g~cm$^{-3}$, which keeps the shift away from the anchor. Since each basis function is nonzero
over at most five knot intervals in each direction, a coefficient in a region without data can
stay near zero, leaving the ideal gas plus the cold curve there, which a global basis such as
Chebyshev polynomials would not allow. The excess and its first three derivatives are continuous,
so its contributions to $c_V$ and $\chi_\rho$ have continuous slopes.

As in the reference equations, the excess vanishes as $\delta$ at low density, so that $\zeta = 1 +
[A(y) + A_2(y)]\,\delta + \mathcal{O}(\delta^2)$ and $A + A_2$ is the reduced second virial
coefficient. The damped term changes $\zeta$ by less than $10^{-3}$ above 0.06~g~cm$^{-3}$. The
knots are three times denser near $\rho_{\rm w} = (\rho_{\rm ref,max}\,\rho_{\rm
DFT,min})^{1/2}$, 0.56 and 0.63~g~cm$^{-3}$ for methane and ammonia, where the reference and
DFT-MD data meet and the pressure rises steeply, and beyond the fitting domain $x$ and $y$ saturate
smoothly toward $\pm1.05$.

The cold pressure $P_{\rm cold} = \rho^2\,du_{\rm cold}/d\rho$ follows the Vinet fit
(Equation~\ref{eq:vinet}) to the positive intercepts of the DFT-MD isochores, with $\rho_0 = 0.33$
and 0.56~g~cm$^{-3}$, $K_0 = 0.50$ and 1.0~GPa, and $K_0' = 7.2$ and 7.4 for methane and ammonia,
respectively, scaled by 0.97 so that no DFT-MD pressure lies below it. It switches on between 0.42
and 0.71~g~cm$^{-3}$ for methane and between 0.85 and 1.3~g~cm$^{-3}$ for ammonia, around and just
above their densest reference states, and above the densest DFT-MD isochore its logarithmic
stiffness relaxes toward 5/3, the free-electron limit.

\subsection{Data, uncertainties, and weights}

Each row of Table~\ref{tab:fitclasses} is a term $k$ of Equation~\ref{eq:objective}. Pressures
and heat capacities enter as fractional errors, energies in units of $R_sT$, entropies in units of
$R_s$, and $\zeta$ as an absolute error. The anchor pressures enter in units of the thermal
pressure of each isochore at 1000~K, or at its first point above 1000~K beyond the DFT-MD
densities, and the anchor energies as differences from 1000~K along each isochore, so that they
constrain $c_V$ without fixing the zero of energy. The uncertainty of the DFT-MD energies rises
linearly in $\ln T$ from $0.3\,R_sT$ below 2500~K to $R_sT$ above 5000~K, where the simulated
fluid begins to dissociate. The laboratory pressures enter with $\sigma_P = \chi_\rho\sigma_\rho$,
for density uncertainties of 0.3 and 0.5\% for \citet{Abdulagatov1996} and \citet{Seitz1996},
respectively, and the uncertainties of the simulated pressures include that of the stiffness
correction, which we calibrate on the virial coefficients below 0.3~g~cm$^{-3}$, on
\citetalias{Setzmann1991} extrapolated to 1100~K above that density, and on the two lowest shocked
states of \citet{Nellis1981}. The Lennard-Jones fluid of \citet{Thol2016} takes $\varepsilon/k_B =
152.3$~K and $\sigma = 3.730$~\AA, fitted to the simulations of \citet{Zhang2007}.

No physical data replace the anchor. Static compression of the solids reaches 202~GPa for
methane and 194~GPa for ammonia, but only near room temperature \citep{Hazen1980,
Datchi2006, Sun2009, Ninet2014}, and first-principles thermal data \citep{Bethkenhagen2013,
Zhang2018} each cover part of the anchor region for one species. In the methane refit, the ab
initio second virial coefficient of \citet{Hellmann2008}, extended classically from 1200 to
$10^4$~K, replaces the Lennard-Jones model of the base fit, and the third comes from the same
potential with a nonadditive correction calibrated against \citetalias{Setzmann1991} at
400--625~K. The 74 states of \citet{Zhang2007} at the DFT-MD densities, where the potential is too
stiff, do not enter the fit. The measurements of \citet{Shmonov1993}, the simulations of
\citet{Belonoshko1991} and \citet{Duan1992b}, and the shocked ammonia gas of
\citet{Dattelbaum2019} serve as checks. So do, for ammonia, the isochores of \citet{Pimputkar2016}
and \citet{Steigerwald2024} and our Monte Carlo simulations of the rigid force field of
\citet{Eckl2008} at 108 states at 800--3000~K and 0.03--0.5~g~cm$^{-3}$, corrected for its
stiffness against \citetalias{Gao2023} at 600--725~K, together with its second virial coefficient
\citep{Hirschfelder1954}.

\begin{deluxetable}{llcc}
\tablewidth{0pt}
\tabletypesize{\footnotesize}
\tablecaption{Uncertainties and weights of the data classes.\label{tab:fitclasses}}
\tablehead{\colhead{Class} & \colhead{Fitted} & \colhead{$\sigma$} & \colhead{$w$}}
\startdata
Reference EOS & $P$ & 0.2\% & 1 \\
 & $U$ & $0.02\,R_sT$ & 1 \\
 & $S$ & $0.02\,R_s$ & 1 \\
 & $c_V$ & 3\% & 1 \\
DFT-MD & $P$ & 2\% & 1 \\
 & $U$ & 0.3--1\,$R_sT$ & 1 \\
Classical simulations & $P$ & 1.2--5\% & 10 \\
Laboratory$^{a}$ & $P$ & $\chi_\rho\sigma_\rho$, 0.75\% & 1 \\
Virial$^{b}$ & $P$ & 1--6~cm$^3$~mol$^{-1}$, 0.5--3\% & 1 \\
 & $\zeta$, dilute$^{c}$ & 1--6~cm$^3$~mol$^{-1}$ & 1 \\
 & $\zeta$ & $10^{-4}$--$6\times10^{-3}$ & 0.2 \\
Anchor & $P$ & 15--65\% of $P_{\rm th}$ & 0.5 \\
 & $\Delta U$ & $0.1\,|\Delta U| + 20\,R_s$~K & 1 \\
LJ fluid & $\zeta$ & 5--15\% & 1 \\
 & $c_V$ & 5--10\% & 1 \\
Second virial (LJ) & $\zeta$ & 0.005--0.03 & 0.2 \\
\enddata
\tablecomments{$P_{\rm th}$ is the thermal pressure of each isochore at 1000~K, or at the temperature
of the point above 1000~K on the isochores denser than the DFT-MD data, and $\Delta U$ is the energy
difference from 1000~K along each isochore. Uncertainties in cm$^3$~mol$^{-1}$ apply to the second virial coefficient.
$^{a}$For methane, this term also holds the pressures of the virial EOS of
\citet{Hellmann2022}, with 0.75\%. $^{b}$Pressures of the second virial coefficient
at $10^{-6}$~g~cm$^{-3}$ and, for methane, of the series in the second and third virial
coefficients at 0.06--0.15~g~cm$^{-3}$. $^{c}$At $10^{-5}$ and $10^{-4}$~g~cm$^{-3}$.}
\end{deluxetable}

\subsection{Constraints}

Since every quantity is affine in $\boldsymbol\theta$ (Equation~\ref{eq:affine}), each bound
of Table~\ref{tab:constraints} is a linear condition on the coefficients. The stability floors keep
$c_V$, $(\partial P/\partial\rho)_T$, and $(\partial P/\partial T)_\rho$ positive, and the floors
on $\chi_\rho$ and $\zeta$ and the ceilings on $c_V$ and the Gr\"uneisen parameter $\gamma_G =
(\partial P/\partial T)_\rho/(\rho c_V)$ stop runaways where no data enter. The floors relax below
about $2.2\,T_c$ and in the critical region, where the reference equations themselves approach
$\chi_\rho = 0$. No stability is imposed in the dome, between the triple point and $T_c$ from 0.9
times the vapor spinodal density to 1.05 times the saturated-liquid density, and within 3\% of
$T_c$ near $\rho_c$, where the surface must carry the van der Waals loop of the reference equations
and two bounds limit its depth. In the reference region, only the bounds on $c_V$ and $S$ and two
looser loop bounds apply, for the reason given in Section~\ref{sec:fitting}.

The methane refit carries further bounds that tie it to the base fit, which is also the delivered
fit of ammonia. The base fit uses the reference, DFT-MD, and anchor classes and, in place of the
virial coefficients, a Lennard-Jones second virial coefficient \citep{Hirschfelder1954} fitted to
that of each reference equation, with $\varepsilon/k_B = 143$ and 667~K and $\sigma = 4.00$ and
2.89~\AA\ for methane and ammonia, respectively. In the refit, no residual of the DFT-MD, anchor,
or out-of-region reference data may exceed the largest of its class in the base fit, no class
median or reference 95th percentile may rise, and the median of each DFT-MD isochore may rise by at
most 0.5 percentage points in $P$ and $0.1\,R_sT$ in $U$. The refit also penalizes the curvature
in $\ln T$ of its changes in $c_V$ and $(\partial P/\partial\rho)_T$, with weights of 1 and 3, on
14 isochores between 0.03~g~cm$^{-3}$ and the lowest DFT-MD isochore at 625--8000~K, and that of
the heat capacity of the shift, with a weight of 1. Finally, one-sided bounds keep the pressure and
energy at every Hugoniot state of Figure~\ref{fig:hugoniot} no farther from the shock data than in
the base fit, which predicts them without shock data, since otherwise the refit moves the methane
Hugoniots away from the data of \citet{Nellis1981} and \citet{Tabak2024}.

\begin{deluxetable}{lll}
\tablewidth{0pt}
\tabletypesize{\footnotesize}
\tablecaption{Bounds imposed on the fitted surface.\label{tab:constraints}}
\tablehead{\colhead{Quantity} & \colhead{Bound} & \colhead{Location}}
\startdata
$c_V$ & $\ge 0.2\,R_s$ & all \\
$c_V$ & $\le 8\,R_s$ & $T < 300$~K \\
$c_V$ & $\le 30\,R_s$ & $T > 1500$~K \\
$(\partial P/\partial\rho)_T$ & $\ge 0.3\,R_sT$ & $T \gtrsim 2.2\,T_c$ \\
$(\partial P/\partial\rho)_T$ & $\ge 10^{-4}\,R_sT$ & $T \lesssim 2.2\,T_c$ \\
$(\partial P/\partial T)_\rho$ & $\ge 10^{-3}\,R_s\rho$ & all \\
$\chi_\rho$ & $\ge 0.90$ & outside the CR \\
$\chi_\rho$ & $\ge 10^{-3}$ & inside the CR \\
$\chi_\rho$ & $\ge 0.95$ & dilute, $T \gtrsim 4\,T_c$ \\
$\zeta$ & $\ge 0.01$ & $T \gtrsim 2.2\,T_c$ \\
$\zeta$ & $\ge 10^{-5}$ & $T \lesssim 2.2\,T_c$ \\
$S$ & $\ge -5\,R_s$ & all \\
$P$ & $\ge 0.5\,P_{\rm cold}$ & all \\
$\gamma_G$ & $\le 4$ & $\rho \le \rho_{\rm DFT,max}$ \\
$\gamma_G$ & $\le 2$ & $\rho \ge 3\,\rho_{\rm DFT,max}$ \\
$P$ & $\ge -3\,\rho R_sT$ & inside the dome \\
$(\partial P/\partial\rho)_T$ & $\ge -10\,R_sT$ & inside the dome \\
$P$ & $\ge -30\,\rho R_sT$ & reference region \\
$(\partial P/\partial\rho)_T$ & $\ge -200\,R_sT$ & reference region \\
\enddata
\tablecomments{``All'' means everywhere outside the dome, inside which only the loop bounds
apply. Inside the reference region (below 531~K and 5~GPa for methane and 544~K and 2~GPa for
ammonia), only the bounds on $c_V$ and $S$ and the looser loop bounds apply. The floors on
$(\partial P/\partial\rho)_T$, $\chi_\rho$, and $\zeta$ change across smooth ramps in $\ln\rho$ and
$\ln T$, and the ceilings on $c_V$ and $\gamma_G$ vary log-linearly between the listed values.
$\rho_c$ and $T_c$ are the critical density and temperature of each reference equation, the
critical region (CR) is $\rho < 3.7\,\rho_c$ and $T < 2.2\,T_c$, and $\rho_{\rm DFT,max}$ is the
density of the densest DFT-MD isochore.}
\end{deluxetable}

\subsection{Solution}

With these bounds, minimizing Equation~\ref{eq:objective} is a convex quadratic program, whose
minimum is global, and an example of shape-constrained spline regression \citep{Pya2015} in which
thermodynamics supplies the shapes. We solve the base fit with a barrier method, starting from
$\boldsymbol\theta = 0$, which satisfies every bound strictly, and the methane refit with a
primal-dual interior-point method \citep{Boyd2004}, imposing the bounds on a grid of about four
points per knot interval and adding points until a grid six times finer shows no violation. A
second pass frees from the stability bounds only the states of the dome inside the first pass's
own loop or near $T_c$. We set $\lambda$ so that, at the unconstrained least-squares solution, the
roughness penalty equals 0.1 of the misfit that this solution removes relative to
$\boldsymbol\theta = 0$, and $\eta$ to $10^{-5}$ of that amount per coefficient, and no penalty
acts on $\Delta u$.

\needspace{4\baselineskip}
\subsection{Delivered tables}\label{app:tables}

For the tables of the fitted surface alone (Section~\ref{sec:res_tables}), we solve $P(\rho,T)
= P$ for $\ln\rho$ on a $601\times601$ grid uniform in $\log P$ and $\log T$, over 1~bar--100~Mbar
and 50--30{,}000~K, by Newton iteration safeguarded by bisection \citep{Press2007}, taking the vapor
root at or below the saturation pressure of the fit and the liquid root above it. The inversion
fails at 2\% of the methane nodes and 7\% of the ammonia nodes, all inside the reference region,
which the delivered tables take from the reference equations or the solids, so we leave them blank.
The delivered tables extend this grid at the same spacing down to 1~mbar, for $826\times601$ nodes,
or 75 per decade in pressure and 216 in temperature. Besides $\rho$, $S$, and $U$, they list $c_V$,
$c_P$, both pressure derivatives, $\zeta$, $\chi_\rho$, $\chi_T = (\partial\ln P/\partial\ln
T)_\rho$, $\Gamma_1$, $\nabla_{\rm ad}$, the sound speed, the blend weight, and flags for the EOS
and the phase of each node, with the derived quantities computed from each EOS at the solved
density, or blended in the bands. Using the gauge freedom of Section~\ref{sec:form}, we add
$s_{\rm off} = 5.5\,R_s$ to $S$ and $u_{\rm off}$ to $U$, $5.19\times10^9$ and
$1.72\times10^{10}$~erg~g$^{-1}$ for methane and ammonia, respectively, both of which remain positive.
Table~\ref{tab:sample} shows a sample of the tables.

\begin{table*}[t!]
\caption{Sample of the delivered $(P,T)$ tables of methane and ammonia. The rows run through the
$826\times601$ grid, with temperature varying fastest, and the table shows the first six rows, six
rows at 1~kbar near 1000~K, and the last six rows. $S$ and $U$ include the offsets $s_{\rm off}$ and
$u_{\rm off}$ of Appendix~\ref{app:tables}. The tables also list the heat capacities, pressure
derivatives, and other quantities of Appendix~\ref{app:tables}, which are omitted here for brevity.}
\label{tab:sample}
\scriptsize
\begin{tabular*}{\textwidth}{@{\extracolsep{\fill}}rrrrrlrrrl}
\hline\hline
 & & \multicolumn{4}{c}{methane} & \multicolumn{4}{c}{Ammonia} \\
\cline{3-6}\cline{7-10}
$P$ & $T$ & $\rho$ & $S$ & $U$ & Phase & $\rho$ & $S$ & $U$ & Phase \\
{[bar]} & [K] & [g~cm$^{-3}$] & [erg~g$^{-1}$~K$^{-1}$] & [erg~g$^{-1}$] & & [g~cm$^{-3}$] & [erg~g$^{-1}$~K$^{-1}$] & [erg~g$^{-1}$] & \\
\hline
1.000E$-$03 & 5.0000E+01 & 5.1238E$-$01 & 5.0179E+07 & 5.9024E+07 & Solid I & 8.6721E$-$01 & 3.0004E+07 & 2.7376E+07 & Solid I \\
1.000E$-$03 & 5.0536E+01 & 5.1213E$-$01 & 5.0397E+07 & 6.9960E+07 & Solid I & 8.6713E$-$01 & 3.0074E+07 & 3.0893E+07 & Solid I \\
1.000E$-$03 & 5.1078E+01 & 5.1187E$-$01 & 5.0616E+07 & 8.1072E+07 & Solid I & 8.6704E$-$01 & 3.0145E+07 & 3.4507E+07 & Solid I \\
1.000E$-$03 & 5.1625E+01 & 5.1161E$-$01 & 5.0836E+07 & 9.2363E+07 & Solid I & 8.6695E$-$01 & 3.0217E+07 & 3.8220E+07 & Solid I \\
1.000E$-$03 & 5.2178E+01 & 5.1135E$-$01 & 5.1057E+07 & 1.0383E+08 & Solid I & 8.6685E$-$01 & 3.0291E+07 & 4.2035E+07 & Solid I \\
1.000E$-$03 & 5.2738E+01 & 5.1108E$-$01 & 5.1279E+07 & 1.1549E+08 & Solid I & 8.6675E$-$01 & 3.0365E+07 & 4.5953E+07 & Solid I \\
\multicolumn{10}{c}{$\vdots$} \\
1.000E+03 & 9.6868E+02 & 1.4322E$-$01 & 1.4500E+08 & 2.7819E+10 & Fluid & 2.0137E$-$01 & 1.3293E+08 & 3.3082E+10 & Fluid \\
1.000E+03 & 9.7906E+02 & 1.4203E$-$01 & 1.4546E+08 & 2.8204E+10 & Fluid & 1.9943E$-$01 & 1.3336E+08 & 3.3460E+10 & Fluid \\
1.000E+03 & 9.8956E+02 & 1.4085E$-$01 & 1.4591E+08 & 2.8595E+10 & Fluid & 1.9750E$-$01 & 1.3381E+08 & 3.3850E+10 & Fluid \\
1.000E+03 & 1.0002E+03 & 1.3968E$-$01 & 1.4637E+08 & 2.8991E+10 & Fluid & 1.9557E$-$01 & 1.3426E+08 & 3.4251E+10 & Fluid \\
1.000E+03 & 1.0109E+03 & 1.3853E$-$01 & 1.4683E+08 & 2.9393E+10 & Fluid & 1.9363E$-$01 & 1.3472E+08 & 3.4665E+10 & Fluid \\
1.000E+03 & 1.0217E+03 & 1.3739E$-$01 & 1.4729E+08 & 2.9800E+10 & Fluid & 1.9166E$-$01 & 1.3520E+08 & 3.5090E+10 & Fluid \\
\multicolumn{10}{c}{$\vdots$} \\
1.000E+08 & 2.8443E+04 & 1.2325E+01 & 2.5538E+08 & 7.9457E+12 & Fluid & 1.3337E+01 & 1.9095E+08 & 6.2542E+12 & Fluid \\
1.000E+08 & 2.8748E+04 & 1.2317E+01 & 2.5634E+08 & 7.9683E+12 & Fluid & 1.3328E+01 & 1.9176E+08 & 6.2725E+12 & Fluid \\
1.000E+08 & 2.9056E+04 & 1.2310E+01 & 2.5733E+08 & 7.9920E+12 & Fluid & 1.3320E+01 & 1.9258E+08 & 6.2913E+12 & Fluid \\
1.000E+08 & 2.9367E+04 & 1.2303E+01 & 2.5833E+08 & 8.0168E+12 & Fluid & 1.3311E+01 & 1.9341E+08 & 6.3108E+12 & Fluid \\
1.000E+08 & 2.9682E+04 & 1.2296E+01 & 2.5937E+08 & 8.0429E+12 & Fluid & 1.3302E+01 & 1.9426E+08 & 6.3310E+12 & Fluid \\
1.000E+08 & 3.0000E+04 & 1.2290E+01 & 2.6043E+08 & 8.0702E+12 & Fluid & 1.3294E+01 & 1.9512E+08 & 6.3518E+12 & Fluid \\
\hline
\end{tabular*}
\end{table*}

\needspace{4\baselineskip}
\section{Data for the solid fits}\label{app:solids}

For ammonia I we fit the heat capacity of \citet{Popov1971}, the volumes of
\citet{Olovsson1959}, \citet{Hewat1979}, \citet{Mills1982}, \citet{Eckert1984}, and
\citet{Kiefte1985}, those of \citet{Hewat1979} and \citet{Eckert1984} scaled from ND$_3$, the bulk
moduli of \citet{Voitovich1971} and \citet{Kiefte1985}, the sound speeds of \citet{Mills1982},
and the melting line of Equation~25 of \citetalias{Gao2023}, with a prior on $K_0'$ from
\citet{Fortes2003}, the entropy of fusion of \citet{Overstreet1937} at the triple point, and the
defect energy of \citet{Popov1971}. It reproduces the heat capacity to 2.3\% above 40~K, the
volumes to 0.8\% (4\% on the melting line of \citet{Mills1982}), the bulk moduli of
\citet{Voitovich1971} to 5\%, the sound speeds to 7\%, and the melting line to 0.3~K, with an
entropy of 0.26~J~mol$^{-1}$~K$^{-1}$ at 0~K. The Brillouin modulus of \citet{Kiefte1985} at
194~K lies 13\% above the fit and 17\% above the ultrasonic modulus of \citet{Voitovich1971}.

For the solid phases II and III, treated as one solid, we fit the DFT-MD pressures of
face-centered cubic ammonia of \citet{Willman2025} (500--2000~K, below 50~GPa), the
room-temperature volumes of \citet{Otto1989} and \citet{Gauthier1988}, the melting-line volumes
of \citet{Mills1982}, and the melting line of Equation~26 of \citetalias{Gao2023} up to 2~GPa,
anchored at the triple point of the liquid and solids I and II of \citetalias{Gao2023} (217.35~K,
0.307~GPa) with the entropy of melting that the Clapeyron equation gives. It follows the melting
line to 4~K, the DFT-MD pressures to 6\% (12\% at two states), and the volumes to about 2\%.

For phases IV and V, again treated as one solid, we fit the room-temperature Vinet EOS of
\citet{Datchi2006} at 4--55~GPa, the ND$_3$ volumes of \citet{Loveday1996} and \citet{Ninet2009}
scaled to NH$_3$, and the volumes of \citet{Otto1989}, anchored on the III--IV line at 300~K with
the transition entropy that the Clapeyron equation gives from the slope of that line
\citep{Ninet2008} and the volume jump of \citet{Datchi2006}, with equal Gibbs energies along the
line up to 650~K. It follows the EOS of \citet{Datchi2006} to 2.6\% and the III--IV line to 20~K.

For methane above 300~K or 5~GPa, where one solid stands for phases I, A, B, and HP, we fit the
room-temperature volumes of \citet{Hazen1980}, \citet{Nakahata1999}, \citet{MaynardCasely2014},
and \citet{Bykov2021} up to 39~GPa, the volumes, heat capacities, and bulk sound speeds of the
quasi-harmonic calculations of \citet{Meyer2022} at 15--105~GPa and 0--1200~K, and the EOS of
\citet{Stringari2021} at 2--5~GPa and 100--300~K. We weight the volumes of \citet{Meyer2022} less
at 15~GPa, where their functional, which lacks dispersion, underbinds the solid, and more at
600--1200~K, where they set the entropy near 100~GPa. The fit reproduces the measured volumes to
1\% below 5.2~GPa and above 20~GPa, but lies 1.6--6.5\% above them at 7--15~GPa, most for phase B,
since one smooth solid cannot follow the volume drop from phase A to B, and it reproduces the
volumes of \citet{Meyer2022} to 0.5--2.1\%. Where the tables switch to the solid of
\citet{Stringari2021}, the two differ by up to 1.5\% in volume and 0.8~$R_s$ in entropy.

\needspace{4\baselineskip}
\section{Derivatives of the delivered tables}\label{app:derivs}

\begin{figure*}[t!]
\centering
\includegraphics[width=\textwidth]{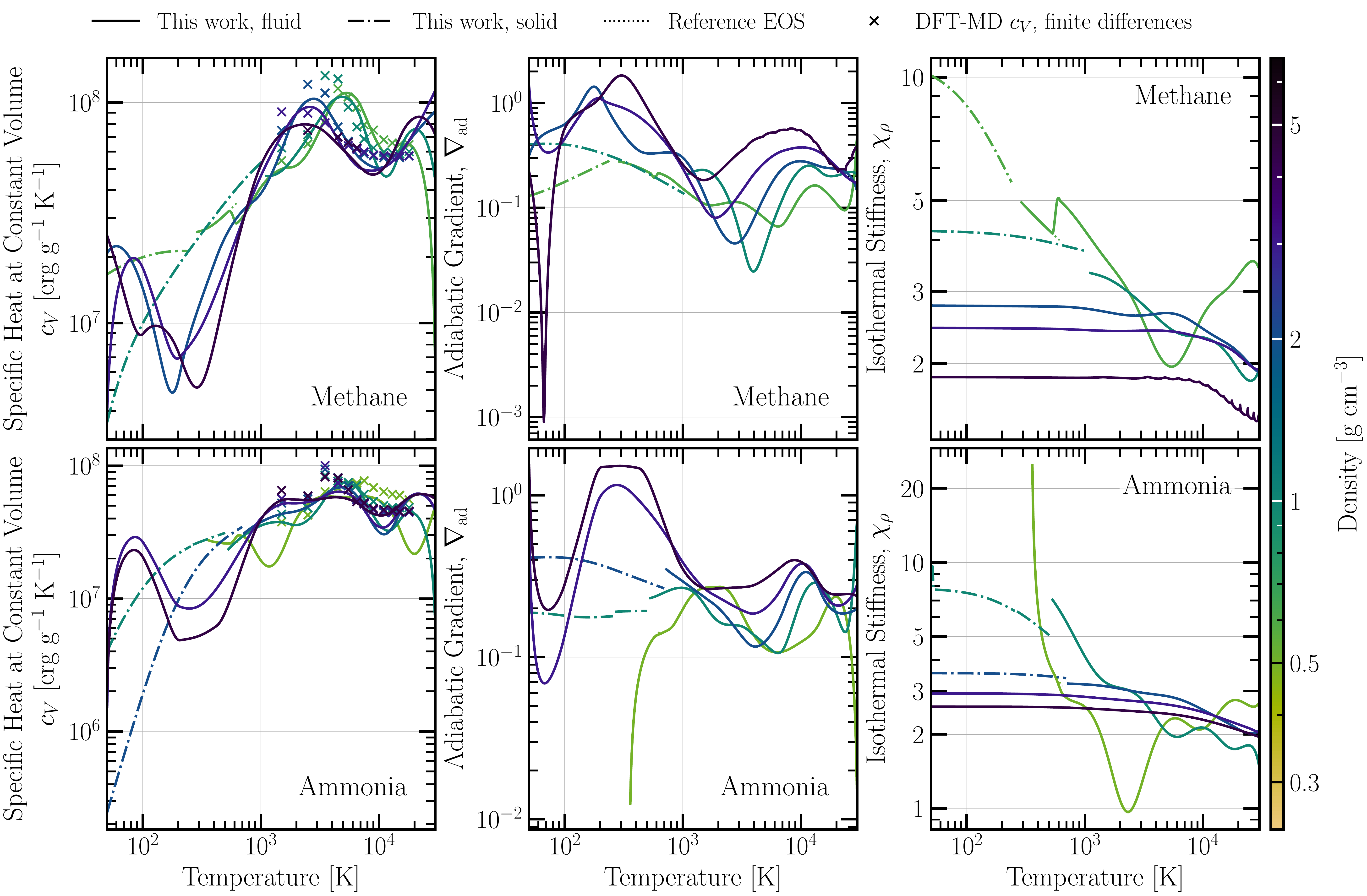}
\caption{Specific heat at constant volume (left), adiabatic gradient $\nabla_{\rm ad} =
(\partial\ln T/\partial\ln P)_S$ (center), and stiffness $\chi_\rho = (\partial\ln
P/\partial\ln\rho)_T$ (right) of the delivered methane (top) and ammonia (bottom) tables on five of
the DFT-MD isochores of Figure~\ref{fig:derivs}, with its colors and line styles, and crosses for
the heat capacity of the quantum-corrected DFT-MD energies. Both $c_V$ and $\chi_\rho$ stay
positive on every isochore, as thermodynamic stability requires.}
\label{fig:derivs_full}
\end{figure*}

Figure~\ref{fig:derivs_full} shows $c_V$, $\nabla_{\rm ad}$, and $\chi_\rho$ of the delivered
tables on five of the DFT-MD isochores of Figure~\ref{fig:derivs}. Both $c_V$ and $\chi_\rho$ stay
positive on every isochore (Equation~\ref{eq:stability}). The isochores break at phase transitions,
the kinks near 530--650~K lie in the blend bands (Section~\ref{sec:phases}), and at low temperature
the densest isochores lie in the solid field, where the tables continue the fitted fluid. At the
cold end of the 0.5~g~cm$^{-3}$ ammonia isochore, $\chi_\rho$ rises and $\nabla_{\rm ad} =
(\partial P/\partial T)_\rho/(\rho c_V\Gamma_1)$ falls steeply as the liquid approaches the dome,
where its pressure drops toward the vapor pressure while its bulk modulus stays large. The
oscillations of $c_V$ and $\nabla_{\rm ad}$ at $10^3$--$10^4$~K reflect small structure in the
fitted surface that second derivatives amplify, and above 20{,}000~K, the temperature of the
hottest DFT-MD states, the isochores extrapolate the surface.

\clearpage

\bibliography{references,references_methods, references_mendeley}{}

@article{Atreya1999,
    title = {{A comparison of the atmospheres of Jupiter and Saturn: deep atmospheric composition, cloud structure, vertical mixing, and origin}},
    year = {1999},
    journal = {Planetary and Space Science},
    author = {Atreya, S K and Wong, M H and Owen, T C and Mahaffy, P R and Niemann, H B and de Pater, I and Drossart, P and Encrenaz, Th},
    pages = {1243--1262},
    volume = {47},
    number = {10-11},
    doi = {10.1016/S0032-0633(99)00047-1}
}

@article{Amoros2026b,
    title = {{Thermal evolution of Uranus and Neptune, hydrogen-water phase separation and the role of methane}},
    year = {2026},
    journal = {arXiv e-prints},
    pages = {arXiv:2611.32107},
    eprint = {2611.32107},
    archivePrefix = {arXiv},
    primaryClass = {astro-ph.EP},
    doi = {10.48550/arXiv.2611.32107},
    author = {{Cano Amoros}, Marina and Tosi, Nicola and Nettelmann, Nadine},
    month = {11},
    url = {http://arxiv.org/abs/2611.32107},
    arxivId = {2611.32107}
}

@article{Setzmann1991,
    title = {{A New Equation of State and Tables of Thermodynamic Properties for Methane Covering the Range from the Melting Line to 625 K at Pressures up to 1000 MPa}},
    year = {1991},
    journal = {Journal of Physical and Chemical Reference Data},
    author = {Setzmann, U. and Wagner, W.},
    number = {6},
    pages = {1061--1155},
    volume = {20},
    doi = {10.1063/1.555898},
    issn = {00472689}
}

@article{Gao2023,
    title = {{A Reference Equation of State with an Associating Term for the Thermodynamic Properties of Ammonia}},
    year = {2023},
    journal = {Journal of Physical and Chemical Reference Data},
    author = {Gao, Kehui and Wu, Jiangtao and Bell, Ian H. and Harvey, Allan H. and Lemmon, Eric W.},
    number = {1},
    pages = {013102},
    volume = {52},
    doi = {10.1063/5.0128269},
    issn = {00472689}
}

@article{Piaulet-Ghorayeb2025,
    title = {{A Window for Water-hydrogen Demixing on Warm Metal-rich Sub-Neptunes}},
    year = {2026},
    journal = {The Astrophysical Journal},
    volume = {1006},
    number = {1},
    pages = {59},
    doi = {10.3847/1538-4357/ae64ff},
    author = {Piaulet-Ghorayeb, Caroline and Thorngren, Daniel P. and Kempton, Eliza M.-R. and Lipper, Justin and Rogers, Leslie and {Correa Horta}, Fernanda and Sun, Shi Lin},
    eprint = {2512.01805},
    archivePrefix = {arXiv},
    arxivId = {2512.01805}
}

@article{Mazevet2019,
    title = {{Ab initio based equation of state of dense water for planetary and exoplanetary modeling}},
    year = {2019},
    journal = {Astronomy and Astrophysics},
    author = {Mazevet, S. and Licari, A. and Chabrier, G. and Potekhin, A. Y.},
    pages = {A128},
    volume = {621},
    doi = {10.1051/0004-6361/201833963},
    issn = {14320746},
    arxivId = {1810.05658}
}

@article{Bergermann2024,
    title = {{Ab initio calculation of the miscibility diagram for mixtures of hydrogen and water}},
    year = {2024},
    journal = {Physical Review B},
    author = {Bergermann, Armin and French, Martin and Redmer, Ronald},
    number = {17},
    month = {5},
    volume = {109},
    publisher = {American Physical Society},
    doi = {10.1103/PhysRevB.109.174107},
    issn = {24699969},
    pages = {174107}
}

@article{Militzer2025,
    pages = {20},
    volume = {990},
    journal = {The Astrophysical Journal},
    title = {{Ab Initio Entropy Calculations of Water Predict the Interiors of Uranus and Neptune to Be 15{\%}--30{\%} Colder than Previous Models}},
    year = {2025},
    author = {Militzer, Burkhard},
    url = {https://doi.org/10.3847/1538-4357/adef48},
    doi = {10.3847/1538-4357/adef48},
    arxivId = {2508.16754}
}

@article{Sur2024a,
    title = {{APPLE: An Evolution Code for Modeling Giant Planets}},
    year = {2024},
    journal = {The Astrophysical Journal},
    author = {Sur, Ankan and Su, Yubo and Tejada Arevalo, Roberto and Chen, Yi-Xian and Burrows, Adam},
    number = {1},
    pages = {104},
    volume = {971},
    publisher = {IOP Publishing},
    url = {http://arxiv.org/abs/2404.14483},
    doi = {10.3847/1538-4357/ad57c3},
    issn = {1538-4357},
    arxivId = {2404.14483}
}

@article{Haldemann2020,
    title = {{AQUA: a collection of H$_2$O equations of state for planetary models}},
    year = {2020},
    journal = {Astronomy and Astrophysics},
    author = {Haldemann, Jonas and Alibert, Yann and Mordasini, Christoph and Benz, Willy},
    pages = {A105},
    volume = {643},
    url = {https://doi.org/10.1051/0004-6361/202038367},
    doi = {10.1051/0004-6361/202038367}
}

@article{Valencia2013,
    pages = {10},
    title = {{Bulk Composition of GJ 1214b and Other Sub-Neptune Exoplanets}},
    year = {2013},
    journal = {Astrophysical Journal},
    author = {Valencia, Diana and Guillot, Tristan and Parmentier, Vivien and Freedman, Richard S.},
    number = {1},
    volume = {775},
    doi = {10.1088/0004-637X/775/1/10},
    issn = {15384357},
    arxivId = {1305.2629}
}

@article{Podolak1995,
    title = {{Comparative models of Uranus and Neptune}},
    year = {1995},
    journal = {Planetary and Space Science},
    author = {Podolak, M. and Weizman, A. and Marley, M.},
    number = {12},
    pages = {1517--1522},
    volume = {43},
    doi = {10.1016/0032-0633(95)00061-5},
    issn = {00320633}
}

@article{Luque2022,
    title = {{Density, not radius, separates rocky and water-rich small planets orbiting M dwarf stars}},
    year = {2022},
    journal = {Science},
    author = {Luque, Rafael and Pall{\'{e}}, Enric},
    number = {6611},
    pages = {1211--1214},
    volume = {377},
    doi = {10.1126/science.abl7164},
    issn = {10959203},
    pmid = {36074855},
    arxivId = {2209.03871}
}

@article{Tejada2025b,
    title = {{Different Inhomogeneous Evolutionary Histories for Uranus and Neptune}},
    year = {2025},
    journal = {The Astrophysical Journal Letters},
    author = {Tejada Arevalo, Roberto},
    pages = {L40},
    volume = {989},
    publisher = {IOP Publishing},
    url = {https://iopscience.iop.org/article/10.3847/2041-8213/adf3a5},
    doi = {10.3847/2041-8213/adf3a5},
    issn = {2041-8213},
    arxivId = {2506.13857}
}

@article{Shorttle2024,
    title = {{Distinguishing Oceans of Water from Magma on Mini-Neptune K2-18b}},
    year = {2024},
    journal = {The Astrophysical Journal Letters},
    author = {Shorttle, Oliver and Jordan, Sean and Nicholls, Harrison and Lichtenberg, Tim and Bower, Dan J.},
    number = {1},
    pages = {L8},
    volume = {962},
    publisher = {IOP Publishing},
    url = {http://dx.doi.org/10.3847/2041-8213/ad206e},
    doi = {10.3847/2041-8213/ad206e},
    issn = {2041-8205},
    arxivId = {2401.05864}
}

@article{Aguichine2025a,
    title = {{Evolution of Steam Worlds: Energetic Aspects}},
    year = {2025},
    journal = {The Astrophysical Journal},
    author = {Aguichine, Artyom and Batalha, Natalie and Fortney, Jonathan J. and Nettelmann, Nadine and Owen, James E. and Kempton, Eliza M.-R.},
    number = {2},
    pages = {186},
    volume = {988},
    publisher = {IOP Publishing},
    url = {http://dx.doi.org/10.3847/1538-4357/add935},
    doi = {10.3847/1538-4357/add935},
    issn = {0004-637X},
    arxivId = {2412.17945}
}

@article{Madhusudhan2021,
    title = {{Habitability and Biosignatures of Hycean Worlds}},
    year = {2021},
    journal = {The Astrophysical Journal},
    author = {Madhusudhan, Nikku and Piette, Anjali A. A. and Constantinou, Savvas},
    number = {1},
    pages = {1},
    volume = {918},
    publisher = {IOP Publishing},
    url = {http://dx.doi.org/10.3847/1538-4357/abfd9c},
    doi = {10.3847/1538-4357/abfd9c},
    issn = {0004-637X},
    arxivId = {2108.10888}
}

@article{Vazan2022ARock,
    title = {{A New Perspective on the Interiors of Ice-rich Planets: Ice-Rock Mixture Instead of Ice on Top of Rock}},
    year = {2022},
    journal = {ApJ},
    author = {Vazan, Allona and Sari, Re'em and Kessel, Ronit},
    pages = {150},
    volume = {926},
    url = {https://doi.org/10.3847/1538-4357/ac458c},
    doi = {10.3847/1538-4357/ac458c}
}

@article{Zhang2026AlkaliJupiter,
    title = {{Alkali Metallicity, Mineral Clouds, and Deep Atmospheric Variability on Jupiter}},
    year = {2026},
    journal = {The Astrophysical Journal},
    author = {Zhang, Xi and Hu, Jiheng and Li, Cheng and Williams, Quentin},
    number = {1},
    month = {4},
    pages = {14},
    volume = {1001},
    url = {https://iopscience.iop.org/article/10.3847/1538-4357/ae4b33},
    doi = {10.3847/1538-4357/ae4b33},
    issn = {0004-637X}
}

@article{Ninet2008,
    title = {{High pressure-high temperature phase diagram of ammonia}},
    year = {2008},
    journal = {Journal of Chemical Physics},
    author = {Ninet, S. and Datchi, F.},
    number = {15},
    pages = {154508},
    volume = {128},
    doi = {10.1063/1.2903491},
    issn = {00219606},
    arxivId = {0801.0913}
}

@article{Young2026,
    title = {{Ice Giants Revisited: Uranus and Neptune as Magma Ocean Worlds}},
    year = {2026},
    journal = {The Astrophysical Journal},
    volume = {1009},
    number = {2},
    pages = {200},
    doi = {10.3847/1538-4357/aea161},
    author = {Young, Edward D. and Marcum, Sarah P. and Werlen, Aaron and Wulff, Paula N.},
    eprint = {2606.18219},
    archivePrefix = {arXiv},
    arxivId = {2606.18219}
}

@article{Morf2025,
    pages = {A183},
    title = {{Icy or rocky? Convective or stable? New interior models of Uranus and Neptune}},
    year = {2025},
    journal = {Astronomy and Astrophysics},
    author = {Morf, Luca and Helled, Ravit},
    month = {12},
    volume = {704},
    publisher = {EDP Sciences},
    doi = {10.1051/0004-6361/202556911},
    issn = {14320746},
    arxivId = {2510.00175}
}

@article{Lin2024,
    title = {{Interior and Gravity Field Models for Uranus Suggest a Mixed-composition Interior: Implications for the Uranus Orbiter and Probe}},
    year = {2025},
    journal = {The Planetary Science Journal},
    author = {Lin, Zifan and Seager, Sara and Weiss, Benjamin P.},
    number = {2},
    pages = {27},
    volume = {6},
    publisher = {IOP Publishing},
    url = {http://arxiv.org/abs/2412.06010},
    doi = {10.3847/PSJ/ada124},
    issn = {2632-3338},
    arxivId = {2412.06010}
}

@article{Helled2011,
    pages = {15},
    title = {{Interior models of Uranus and Neptune}},
    year = {2011},
    journal = {Astrophysical Journal},
    author = {Helled, Ravit and Anderson, John D. and Podolak, Morris and Schubert, Gerald},
    number = {1},
    volume = {726},
    doi = {10.1088/0004-637X/726/1/15},
    issn = {15384357},
    arxivId = {1010.5546}
}

@article{Tejada2025a,
    title = {{Jupiter Evolutionary Models Incorporating Stably Stratified Regions}},
    year = {2025},
    journal = {The Astrophysical Journal},
    author = {Tejada Arevalo, Roberto and Sur, Ankan and Su, Yubo and Burrows, Adam},
    number = {2},
    pages = {243},
    volume = {979},
    publisher = {IOP Publishing},
    url = {https://iopscience.iop.org/article/10.3847/1538-4357/ada030},
    doi = {10.3847/1538-4357/ada030},
    issn = {1538-4357},
    arxivId = {2410.12899}
}

@article{Wogan2024,
    title = {{JWST Observations of K2-18b Can Be Explained by a Gas-rich Mini-Neptune with No Habitable Surface}},
    year = {2024},
    journal = {The Astrophysical Journal Letters},
    author = {Wogan, Nicholas F. and Batalha, Natasha E. and Zahnle, Kevin J. and Krissansen-Totton, Joshua and Tsai, Shang-Min and Hu, Renyu},
    number = {1},
    pages = {L7},
    volume = {963},
    doi = {10.3847/2041-8213/ad2616},
    issn = {2041-8205},
    arxivId = {2401.11082}
}

@article{Howe2014,
    pages = {173},
    title = {{Mass-radius relations and core-envelope decompositions of super-earths and sub-neptunes}},
    year = {2014},
    journal = {Astrophysical Journal},
    author = {Howe, Alex R. and Burrows, Adam and Verne, Wesley},
    number = {2},
    volume = {787},
    doi = {10.1088/0004-637X/787/2/173},
    issn = {15384357},
    arxivId = {1402.4818}
}

@article{Queyroux2019,
    title = {{Melting curve and chemical stability of ammonia at high pressure: Combined x-ray diffraction and Raman study}},
    year = {2019},
    journal = {Physical Review B},
    author = {Queyroux, Jean Antoine and Ninet, Sandra and Weck, Gunnar and Garbarino, Gaston and Plisson, Thomas and Mezouar, Mohamed and Datchi, Frédéric},
    number = {13},
    pages = {134107},
    volume = {99},
    publisher = {American Physical Society},
    url = {https://doi.org/10.1103/PhysRevB.99.134107},
    doi = {10.1103/PhysRevB.99.134107},
    issn = {24699969}
}

@article{Helled2015,
    title = {{Methane Planets and Their Mass-Radius Relation}},
    year = {2015},
    journal = {Astrophysical Journal Letters},
    author = {Helled, Ravit and Podolak, Morris and Vos, Eran},
    number = {2},
    pages = {L11},
    volume = {805},
    publisher = {IOP Publishing},
    url = {http://dx.doi.org/10.1088/2041-8205/805/2/L11},
    doi = {10.1088/2041-8205/805/2/L11},
    issn = {20418213},
    arxivId = {1505.00139}
}

@article{Karkoschka1998,
    title = {{Methane, Ammonia, and Temperature Measurements of the Jovian Planets and Titan from CCD-Spectrophotometry}},
    year = {1998},
    journal = {Icarus},
    author = {Karkoschka, Erich},
    number = {1},
    pages = {134--146},
    volume = {133},
    doi = {10.1006/icar.1998.5913},
    issn = {00191035}
}

@article{Soubiran2015,
    title = {{Miscibility Calculations for Water and Hydrogen in Giant Planets}},
    year = {2015},
    journal = {Astrophysical Journal},
    author = {Soubiran, François and Militzer, Burkhard},
    number = {2},
    pages = {228},
    volume = {806},
    publisher = {IOP Publishing},
    url = {http://dx.doi.org/10.1088/0004-637X/806/2/228},
    doi = {10.1088/0004-637X/806/2/228},
    issn = {15384357}
}

@article{Nettelmann2013a,
    title = {{New indication for a dichotomy in the interior structure of Uranus and Neptune from the application of modified shape and rotation data}},
    year = {2013},
    journal = {Planetary and Space Science},
    author = {Nettelmann, N. and Helled, R. and Fortney, J. J. and Redmer, R.},
    pages = {143--151},
    volume = {77},
    publisher = {Elsevier},
    url = {http://dx.doi.org/10.1016/j.pss.2012.06.019},
    doi = {10.1016/j.pss.2012.06.019},
    issn = {00320633},
    arxivId = {1207.2309}
}

@article{Ohno2023,
    title = {{Nitrogen as a Tracer of Giant Planet Formation. I. A Universal Deep Adiabatic Profile and Semianalytical Predictions of Disequilibrium Ammonia Abundances in Warm Exoplanetary Atmospheres}},
    year = {2023},
    journal = {The Astrophysical Journal},
    author = {Ohno, Kazumasa and Fortney, Jonathan J.},
    number = {1},
    pages = {18},
    volume = {946},
    doi = {10.3847/1538-4357/acafed},
    issn = {0004-637X},
    arxivId = {2211.16876}
}

@article{Guillot2010,
    title = {{On the radiative equilibrium of irradiated planetary atmospheres}},
    year = {2010},
    journal = {Astronomy and Astrophysics},
    author = {Guillot, T.},
    pages = {A27},
    volume = {520},
    doi = {10.1051/0004-6361/200913396},
    issn = {00046361},
    arxivId = {1006.4702}
}

@article{Tejada2026b,
    title = {{ORCHARD: A General Planetary Evolution Code}},
    year = {2026},
    journal = {The Astrophysical Journal},
    author = {Tejada Arevalo, Roberto and Burrows, Adam and Sur, Ankan and Su, Yubo},
    number = {1},
    month = {10},
    pages = {44},
    volume = {1010},
    url = {https://iopscience.iop.org/article/10.3847/1538-4357/ae9f4b},
    doi = {10.3847/1538-4357/ae9f4b},
    issn = {0004-637X}
}

@article{Militzer2024b,
    title = {{Phase separation of planetary ices explains nondipolar magnetic fields of Uranus and Neptune}},
    year = {2024},
    journal = {Proceedings of the National Academy of Sciences of the United States of America},
    author = {Militzer, Burkhard},
    number = {49},
    pages = {e2403981121},
    volume = {121},
    doi = {10.1073/pnas.2403981121},
    issn = {10916490},
    pmid = {39585980}
}

@article{Bethkenhagen2017,
    title = {{Planetary Ices and the Linear Mixing Approximation}},
    year = {2017},
    journal = {The Astrophysical Journal},
    author = {Bethkenhagen, M. and Meyer, E. R. and Hamel, S. and Nettelmann, N. and French, M. and Scheibe, L. and Ticknor, C. and Collins, L. A. and Kress, J. D. and Fortney, J. J. and Redmer, R.},
    number = {1},
    pages = {67},
    volume = {848},
    publisher = {IOP Publishing},
    url = {http://dx.doi.org/10.3847/1538-4357/aa8b14},
    doi = {10.3847/1538-4357/aa8b14},
    issn = {0004-637X},
    arxivId = {1709.04133}
}

@article{Fortney2007,
    title = {{Planetary Radii across Five Orders of Magnitude in Mass and Stellar Insolation: Application to Transits}},
    year = {2007},
    journal = {ApJ},
    author = {Fortney, J J and Marley, M S and Barnes, J W},
    pages = {1661--1672},
    volume = {659},
    doi = {10.1086/512120}
}

@article{Seager2007MASS-RADIUSEXOPLANETS,
    title = {{Mass--Radius Relationships for Solid Exoplanets}},
    year = {2007},
    journal = {ApJ},
    author = {Seager, S and Kuchner, M and Hier-Majumder, C A and Militzer, B},
    month = {11},
    pages = {1279--1297},
    volume = {669},
    url = {https://iopscience.iop.org/article/10.1086/521346/pdf},
    doi = {10.1086/521346}
}

@article{Muller2026ResizingRadii,
    doi = {10.1093/mnras/stag758},
    pages = {stag758},
    volume = {549},
    journal = {Monthly Notices of the Royal Astronomical Society},
    title = {{Resizing the giants: How modelling adiabatic interiors impacts predicted planetary radii}},
    year = {2026},
    author = {M{\"{u}}ller, Simon and Helled, Ravit},
    month = {3},
    url = {http://arxiv.org/abs/2603.24779},
    arxivId = {2603.24779}
}

@article{Nakahata1999,
    title = {{Structural studies of solid methane at high pressures}},
    year = {1999},
    journal = {Chemical Physics Letters},
    author = {Nakahata, I. and Matsui, N. and Akahama, Y. and Kawamura, H.},
    number = {3-4},
    pages = {359--362},
    volume = {302},
    doi = {10.1016/S0009-2614(99)00092-5},
    issn = {00092614}
}

@article{Tejada2026a,
    title = {{Sub-Neptune Memories. I. Implications of Inefficient Mantle Cooling and Silicate Rain}},
    year = {2026},
    journal = {The Astrophysical Journal},
    author = {Tejada Arevalo, Roberto and Gupta, Akash and Burrows, Adam and Zheng, Donghao and Tang, Yao and Deng, Jie},
    number = {2},
    month = {4},
    pages = {243},
    volume = {1001},
    url = {https://iopscience.iop.org/article/10.3847/1538-4357/ae5483},
    doi = {10.3847/1538-4357/ae5483},
    issn = {0004-637X}
}

@article{Morf2024,
    doi = {10.1051/0004-6361/202450698},
    title = {{The interior of Uranus}},
    year = {2024},
    journal = {A{\&}A},
    author = {Morf, Luca and Muller, Simon and Helled, Ravit},
    pages = {A105},
    volume = {690}
}

@article{Gupta2025b,
    title = {{The miscibility of hydrogen and water in planetary atmospheres and interiors}},
    year = {2025},
    journal = {The Astrophysical Journal Letters},
    author = {Gupta, Akash and Stixrude, Lars and Schlichting, Hilke E.},
    number = {2},
    pages = {L35},
    volume = {982},
    publisher = {IOP Publishing},
    url = {http://arxiv.org/abs/2407.04685},
    doi = {10.3847/2041-8213/adb631},
    issn = {20418213},
    arxivId = {2407.04685}
}

@article{Howard2025,
    title = {{The Possibility of Hydrogen-Water Demixing in Uranus, Neptune, K2-18b and TOI-270d}},
    year = {2025},
    journal = {Astronomy {\&} Astrophysics},
    volume = {703},
    pages = {A154},
    doi = {10.1051/0004-6361/202556322},
    author = {Howard, Saburo and Helled, Ravit and Bergermann, Armin and Redmer, Ronald},
    url = {http://arxiv.org/abs/2507.06288},
    arxivId = {2507.06288}
}

@article{Bailey2021,
    title = {{Thermodynamically governed interior models of Uranus and Neptune}},
    year = {2021},
    journal = {Planetary Science Journal},
    author = {Bailey, Elizabeth and Stevenson, David J.},
    number = {2},
    pages = {64},
    volume = {2},
    publisher = {IOP Publishing},
    url = {http://dx.doi.org/10.3847/PSJ/abd1e0},
    doi = {10.3847/PSJ/abd1e0},
    issn = {26323338},
    arxivId = {2012.04166}
}

@article{Cheng2023,
    title = {{Thermodynamics of diamond formation from hydrocarbon mixtures in planets}},
    year = {2023},
    journal = {Nature Communications},
    author = {Cheng, Bingqing and Hamel, Sebastien and Bethkenhagen, Mandy},
    number = {1},
    pages = {1104},
    volume = {14},
    publisher = {Springer US},
    doi = {10.1038/s41467-023-36841-1},
    issn = {20411723},
    pmid = {36843123}
}

@article{Molter2021,
    pages = {3},
    title = {{Tropospheric composition and circulation of Uranus with ALMA and the VLA}},
    year = {2021},
    journal = {Planetary Science Journal},
    author = {Molter, Edward M. and de Pater, Imke and Luszcz-Cook, Statia and Tollefson, Joshua and Sault, Robert J. and Butler, Bryan and de Boer, David},
    number = {1},
    volume = {2},
    publisher = {IOP Publishing},
    doi = {10.3847/PSJ/abc48a},
    issn = {26323338},
    arxivId = {2010.11154}
}

@article{Helled2020,
    pages = {38},
    title = {{Uranus and Neptune: Origin, Evolution and Internal Structure}},
    year = {2020},
    journal = {Space Science Reviews},
    author = {Helled, Ravit and Nettelmann, Nadine and Guillot, Tristan},
    number = {3},
    volume = {216},
    publisher = {The Author(s)},
    url = {http://dx.doi.org/10.1007/s11214-020-00660-3},
    doi = {10.1007/s11214-020-00660-3},
    issn = {15729672},
    arxivId = {1909.04891}
}

@article{Swesty1996ThermodynamicallyTables,
    doi = {10.1006/jcph.1996.0162},
    journal = {Journal of Computational Physics},
    title = {{Thermodynamically Consistent Interpolation for Equation of State Tables}},
    year = {1996},
    author = {Swesty, F Douglas},
    pages = {118--127},
    volume = {127}
}

@BOOK{deBoor1978,
  author    = {de Boor, C.},
  title     = {A Practical Guide to Splines},
  publisher = {Springer-Verlag},
  address   = {New York},
  year      = {1978}
}

@ARTICLE{Eilers1996,
  author  = {Eilers, P. H. C. and Marx, B. D.},
  title   = {Flexible Smoothing with B-splines and Penalties},
  journal = {Statistical Science},
  volume  = {11},
  number  = {2},
  pages   = {89--121},
  year    = {1996},
  doi     = {10.1214/ss/1038425655}
}

@BOOK{Boyd2004,
  author    = {Boyd, S. and Vandenberghe, L.},
  title     = {Convex Optimization},
  publisher = {Cambridge University Press},
  year      = {2004}
}

@BOOK{Press2007,
  author    = {Press, W. H. and Teukolsky, S. A. and Vetterling, W. T. and Flannery, B. P.},
  title     = {Numerical Recipes: The Art of Scientific Computing},
  edition   = {3rd},
  publisher = {Cambridge University Press},
  year      = {2007}
}

@ARTICLE{Chase1998,
  author  = {Chase, M. W.},
  title   = {{NIST-JANAF} Thermochemical Tables, Fourth Edition},
  journal = {Journal of Physical and Chemical Reference Data Monographs},
  volume  = {9},
  pages   = {1--1951},
  year    = {1998}
}

@ARTICLE{Pya2015,
  author  = {Pya, N. and Wood, S. N.},
  title   = {Shape Constrained Additive Models},
  journal = {Statistics and Computing},
  volume  = {25},
  pages   = {543--559},
  year    = {2015},
  doi     = {10.1007/s11222-013-9448-7}
}

@BOOK{Callen1985,
   author = {{Callen}, H.~B.},
    title = {Thermodynamics and an Introduction to Thermostatistics},
  edition = {2nd},
publisher = {Wiley},
  address = {New York},
     year = 1985
}

@ARTICLE{Vinet1987,
   author = {{Vinet}, P. and {Ferrante}, J. and {Rose}, J.~H. and {Smith}, J.~R.},
    title = {Compressibility of solids},
  journal = {J. Geophys. Res.},
     year = 1987,
   volume = 92,
    pages = {9319-9325},
      doi = {10.1029/JB092iB09p09319}
}

@BOOK{Poirier2000,
   author = {{Poirier}, J.-P.},
    title = {Introduction to the Physics of the Earth's Interior},
  edition = {2nd},
publisher = {Cambridge University Press},
  address = {Cambridge},
     year = 2000
}

@BOOK{Hirschfelder1954,
   author = {{Hirschfelder}, J.~O. and {Curtiss}, C.~F. and {Bird}, R.~B.},
    title = {Molecular Theory of Gases and Liquids},
publisher = {Wiley},
  address = {New York},
     year = 1954
}

@BOOK{Shimanouchi1972,
   author = {{Shimanouchi}, T.},
    title = {Tables of Molecular Vibrational Frequencies, Consolidated Volume I},
   series = {NSRDS-NBS},
   number = 39,
publisher = {National Bureau of Standards},
  address = {Washington, DC},
     year = 1972
}

@ARTICLE{Hazen1980,
  author = {{Hazen}, R.~M. and {Mao}, H.~K. and {Finger}, L.~W. and {Bell}, P.~M.},
  title = {Structure and compression of crystalline methane at high pressure and room temperature},
  journal = {Applied Physics Letters}, year = 1980, volume = 37, number = 3, pages = {288--289},
  doi = {10.1063/1.91909}}

@ARTICLE{Sun2009,
  author = {{Sun}, L. and {Yi}, W. and {Wang}, L. and {Shu}, J. and {Sinogeikin}, S. and {Meng}, Y. and {Shen}, G. and {Bai}, L. and {Li}, Y. and {Liu}, J. and {Mao}, H.-k. and {Mao}, W.~L.},
  title = {X-ray diffraction studies and equation of state of methane at 202 GPa},
  journal = {Chemical Physics Letters}, year = 2009, volume = 473, pages = {72--74},
  doi = {10.1016/j.cplett.2009.03.072}}

@ARTICLE{Datchi2006,
  author = {{Datchi}, F. and {Ninet}, S. and {Gauthier}, M. and {Saitta}, A.~M. and {Canny}, B. and {Decremps}, F.},
  title = {Solid ammonia at high pressure: A single-crystal x-ray diffraction study to 123 GPa},
  journal = {Physical Review B}, year = 2006, volume = 73, pages = {174111},
  doi = {10.1103/PhysRevB.73.174111}}

@ARTICLE{Ninet2014,
  author = {{Ninet}, S. and {Datchi}, F. and {Dumas}, P. and {Mezouar}, M. and {Garbarino}, G. and {Mafety}, A. and {Pickard}, C.~J. and {Needs}, R.~J. and {Saitta}, A.~M.},
  title = {Experimental and theoretical evidence for an ionic crystal of ammonia at high pressure},
  journal = {Physical Review B}, year = 2014, volume = 89, pages = {174103},
  doi = {10.1103/PhysRevB.89.174103}}

@ARTICLE{Gao2010,
  author = {{Gao}, G. and {Oganov}, A.~R. and {Ma}, Y. and {Wang}, H. and {Li}, P. and {Li}, Y. and {Iitaka}, T. and {Zou}, G.},
  title = {Dissociation of methane under high pressure},
  journal = {Journal of Chemical Physics}, year = 2010, volume = 133, pages = {144508},
  doi = {10.1063/1.3488102}}

@ARTICLE{Qian2016,
  author = {{Qian}, G.-R. and {Niu}, H. and {Hu}, C.-H. and {Oganov}, A.~R. and {Zeng}, Q. and {Zhou}, H.-Y.},
  title = {Diverse Chemistry of Stable Hydronitrogens, and Implications for Planetary and Materials Sciences},
  journal = {Scientific Reports}, year = 2016, volume = 6, pages = {25947},
  doi = {10.1038/srep25947}}

@ARTICLE{Bethkenhagen2013,
  author = {{Bethkenhagen}, M. and {French}, M. and {Redmer}, R.},
  title = {Equation of state and phase diagram of ammonia at high pressures from ab initio simulations},
  journal = {Journal of Chemical Physics}, year = 2013, volume = 138, pages = {234504},
  doi = {10.1063/1.4810883}}

@ARTICLE{Zhang2018,
  author = {{Zhang}, S. and {Militzer}, B. and {Benedict}, L.~X. and {Soubiran}, F. and {Sterne}, P.~A. and {Driver}, K.~P.},
  title = {Path integral Monte Carlo simulations of dense carbon-hydrogen plasmas},
  journal = {Journal of Chemical Physics}, year = 2018, volume = 148, pages = {102318},
  doi = {10.1063/1.5001208}}

@ARTICLE{Kerley1980,
  author = {{Kerley}, G.~I.},
  title = {A theoretical equation of state for methane},
  journal = {Journal of Applied Physics}, year = 1980, volume = 51, number = 10, pages = {5368--5374},
  doi = {10.1063/1.327452}}

@ARTICLE{Hellmann2008,
  author = {{Hellmann}, R. and {Bich}, E. and {Vogel}, E.},
  title = {Ab initio intermolecular potential energy surface and second pressure virial coefficients of methane},
  journal = {Journal of Chemical Physics}, year = 2008, volume = 128, pages = {214303},
  doi = {10.1063/1.2932103}}

@ARTICLE{Hellmann2022,
  author = {{Hellmann}, R.},
  title = {Eighth-Order Virial Equation of State for Methane from Accurate Two-Body and Nonadditive Three-Body Intermolecular Potentials},
  journal = {Journal of Physical Chemistry B}, year = 2022, volume = 126, number = 21, pages = {3920--3930},
  doi = {10.1021/acs.jpcb.2c01830}}

@ARTICLE{Dattelbaum2019,
  author = {{Dattelbaum}, D.~M. and {Lang}, J.~M. and {Goodwin}, P.~M. and {Gibson}, L.~L. and {Gammel}, W.~P. and {Coe}, J.~D. and {Ticknor}, C. and {Leiding}, J.~A.},
  title = {Shockwave compression and dissociation of ammonia gas},
  journal = {Journal of Chemical Physics}, year = 2019, volume = 150, pages = {024305},
  doi = {10.1063/1.5063012}}

@ARTICLE{Stringari2021,
  author = {{Stringari}, P. and {Campestrini}, M. and {Hoceini}, S. and {Atig}, D.},
  title = {Gibbs Free Energy Equation of State for Solid Methane from 21 to 300 K and up to 5000 MPa},
  journal = {Journal of Chemical \& Engineering Data}, year = 2021, volume = 66, number = 2,
  pages = {1157--1171}, doi = {10.1021/acs.jced.0c00960}}

@ARTICLE{Overstreet1937,
  author = {{Overstreet}, R. and {Giauque}, W.~F.},
  title = {Ammonia. The Heat Capacity and Vapor Pressure of Solid and Liquid. Heat of Vaporization. The Entropy Values from Thermal and Spectroscopic Data},
  journal = {Journal of the American Chemical Society}, year = 1937, volume = 59, number = 2,
  pages = {254--259}, doi = {10.1021/ja01281a008}}

@article{Abramson2011,
  author  = {Abramson, Evan H.},
  title   = {{Melting curves of argon and methane}},
  journal = {High Pressure Research},
  volume  = {31},
  number  = {4},
  pages   = {549--554},
  year    = {2011},
  doi     = {10.1080/08957959.2011.629617}
}

@article{Cheng1975,
  author  = {Cheng, V. M. and Daniels, W. B. and Crawford, R. K.},
  title   = {{Melting parameters of methane and nitrogen from 0 to 10 kbar}},
  journal = {Physical Review B},
  volume  = {11},
  number  = {10},
  pages   = {3972--3975},
  year    = {1975},
  doi     = {10.1103/PhysRevB.11.3972}
}

@article{FraySchmitt2009,
  author  = {Fray, N. and Schmitt, B.},
  title   = {{Sublimation of ices of astrophysical interest: A bibliographic review}},
  journal = {Planetary and Space Science},
  volume  = {57},
  number  = {14-15},
  pages   = {2053--2080},
  year    = {2009},
  doi     = {10.1016/j.pss.2009.09.011}
}

@article{Armstrong1955,
  author  = {Armstrong, George T. and Brickwedde, F. G. and Scott, R. B.},
  title   = {{Vapor pressures of the methanes}},
  journal = {Journal of Research of the National Bureau of Standards},
  volume  = {55},
  number  = {1},
  pages   = {39--52},
  year    = {1955},
  doi     = {10.6028/jres.055.005}
}

@article{Cacciani2019,
  author  = {Cacciani, Patrice and {\v{C}}erm{\'a}k, Peter and Pardanaud, C{\'e}dric and Valentov{\'a}, Gabriela and Cosl{\'e}ou, Jean and Martin, C{\'e}line and Coussan, St{\'e}phane and Noble, Jennifer A. and Addab, Younes and Boursier, Corinne and Jeseck, Pascal and Bertin, Mathieu and Fillion, Jean-Hugues and Michaut, Xavier},
  title   = {{Spectroscopic Measurements of Methane Solid--Gas Equilibrium Clapeyron Curve between 40 and 77 K}},
  journal = {Journal of Physical Chemistry A},
  volume  = {123},
  number  = {16},
  pages   = {3518--3534},
  year    = {2019},
  doi     = {10.1021/acs.jpca.9b01278}
}

@article{Grundy2024,
  author  = {Grundy, W. M. and Tegler, S. C. and Steckloff, J. K. and Tan, S. P. and Loeffler, M. J. and Jasko, A. V. and Koga, K. J. and Blakley, B. P. and Raposa, S. M. and Engle, A. E. and Thieberger, C. L. and Hanley, J. and Lindberg, G. E. and Gomez, M. D. and Madden-Watson, A. O.},
  title   = {{Laboratory measurement of volatile ice vapor pressures with a quartz crystal microbalance}},
  journal = {Icarus},
  volume  = {410},
  pages   = {115767},
  year    = {2024},
  doi     = {10.1016/j.icarus.2023.115767}
}

@article{Bykov2021,
  author  = {Bykov, Maxim and Bykova, Elena and Pickard, Chris J. and Martinez-Canales, Miguel and Glazyrin, Konstantin and Smith, Jesse S. and Goncharov, Alexander F.},
  title   = {{Structural and vibrational properties of methane up to 71 GPa}},
  journal = {Physical Review B},
  volume  = {104},
  number  = {18},
  pages   = {184105},
  year    = {2021},
  doi     = {10.1103/PhysRevB.104.184105}
}

@article{MaynardCasely2014,
  author  = {Maynard-Casely, H. E. and Lundegaard, L. F. and Loa, I. and McMahon, M. I. and Gregoryanz, E. and Nelmes, R. J. and Loveday, J. S.},
  title   = {{The crystal structure of methane B at 8 GPa---An $\alpha$-Mn arrangement of molecules}},
  journal = {Journal of Chemical Physics},
  volume  = {141},
  number  = {23},
  pages   = {234313},
  year    = {2014},
  doi     = {10.1063/1.4903813}
}

@article{Meyer2022,
  author  = {Meyer, Dylan W. and Hsieh, Wen-Pin and Hsu, Han and Kuo, Ching-Yi and Lin, Jung-Fu},
  title   = {{Thermal Conductivity and Compressional Velocity of Methane at High Pressure: Insights Into Thermal Transport Properties of Icy Planet Interiors}},
  journal = {Journal of Geophysical Research: Planets},
  volume  = {127},
  number  = {3},
  pages   = {e2021JE007059},
  year    = {2022},
  doi     = {10.1029/2021JE007059}
}

@article{Wang2026b,
  author  = {Wang, Mengnan and Pe{\~n}a-Alvarez, Miriam and Howie, Ross T. and Gregoryanz, Eugene},
  title   = {{Revisiting the Phase Diagram of Methane}},
  journal = {Physical Review Letters},
  volume  = {136},
  number  = {4},
  pages   = {046101},
  year    = {2026},
  doi     = {10.1103/7hxd-hhjf}
}

@article{Popov1971,
  author = {{Popov}, V.~A. and {Manzhelii}, V.~G. and {Bagatskii}, M.~I.},
  title = {Heat capacity of solid NH{$_3$}},
  journal = {Journal of Low Temperature Physics}, year = 1971, volume = 5, number = 4,
  pages = {427--433}, doi = {10.1007/BF00629535}}

@article{Voitovich1971,
  author = {{Voitovich}, E.~I. and {Tolkachev}, A.~M. and {Manzhelii}, V.~G.},
  title = {Adiabatic compressibility of solid gases},
  journal = {Journal of Low Temperature Physics}, year = 1971, volume = 5, number = 4,
  pages = {435--446}, doi = {10.1007/BF00629536}}

@article{Kiefte1985,
  author = {{Kiefte}, H. and {Breckon}, S.~W. and {Penney}, R. and {Clouter}, M.~J.},
  title = {Elastic constants of ammonia by Brillouin spectroscopy},
  journal = {Journal of Chemical Physics}, year = 1985, volume = 83, number = 9,
  pages = {4738--4743}, doi = {10.1063/1.448999}}

@article{Olovsson1959,
  author = {{Olovsson}, I. and {Templeton}, D.~H.},
  title = {X-ray study of solid ammonia},
  journal = {Acta Crystallographica}, year = 1959, volume = 12, number = 11,
  pages = {832--836}, doi = {10.1107/S0365110X59002420}}

@article{Hewat1979,
  author = {{Hewat}, A.~W. and {Riekel}, C.},
  title = {The crystal structure of deuteroammonia between 2 and 180 K by neutron powder profile refinement},
  journal = {Acta Crystallographica Section A}, year = 1979, volume = 35, number = 4,
  pages = {569--571}, doi = {10.1107/S0567739479001340}}

@article{Eckert1984,
  author = {{Eckert}, J. and {Mills}, R.~L. and {Satija}, S.~K.},
  title = {Structure of ND{$_3$} solids I and II at high pressure by neutron diffraction},
  journal = {Journal of Chemical Physics}, year = 1984, volume = 81, number = 12,
  pages = {6034--6038}, doi = {10.1063/1.447605}}

@article{Mills1982,
  author = {{Mills}, R.~L. and {Liebenberg}, D.~H. and {Pruzan}, P.},
  title = {Phase diagram and transition properties of condensed ammonia to 10 kbar},
  journal = {Journal of Physical Chemistry}, year = 1982, volume = 86, number = 26,
  pages = {5219--5222}, doi = {10.1021/j100223a030}}

@article{Fortes2003,
  author = {{Fortes}, A.~D. and {Brodholt}, J.~P. and {Wood}, I.~G. and {Vo{\v{c}}adlo}, L.},
  title = {Hydrogen bonding in solid ammonia from \textit{ab initio} calculations},
  journal = {Journal of Chemical Physics}, year = 2003, volume = 118, number = 13,
  pages = {5987--5994}, doi = {10.1063/1.1555630}}

@article{Willman2025,
  author = {{Willman}, J.~T. and {Perriot}, R. and {Ticknor}, C.},
  title = {Accurate and efficient parameterization of an atomic cluster expansion (ACE) potential for ammonia under extreme conditions},
  journal = {Journal of Chemical Physics}, year = 2025, volume = 162, number = 14,
  pages = {144316}, doi = {10.1063/5.0252373}}

@article{Otto1989,
  author = {{Otto}, J.~W. and {Porter}, R.~F. and {Ruoff}, A.~L.},
  title = {Equation of state of solid ammonia (NH{$_3$}) to 56 GPa},
  journal = {Journal of Physics and Chemistry of Solids}, year = 1989, volume = 50, number = 2,
  pages = {171--175}, doi = {10.1016/0022-3697(89)90414-9}}

@article{Loveday1996,
  author = {{Loveday}, J.~S. and {Nelmes}, R.~J. and {Marshall}, W.~G. and {Besson}, J.~M. and {Klotz}, S. and {Hamel}, G.},
  title = {Structure of Deuterated Ammonia IV},
  journal = {Physical Review Letters}, year = 1996, volume = 76, number = 1,
  pages = {74--77}, doi = {10.1103/PhysRevLett.76.74}}

@article{Ninet2012,
  author = {{Ninet}, S. and {Datchi}, F. and {Saitta}, A.~M.},
  title = {Proton Disorder and Superionicity in Hot Dense Ammonia Ice},
  journal = {Physical Review Letters}, year = 2012, volume = 108, number = 16,
  pages = {165702}, doi = {10.1103/PhysRevLett.108.165702}}

@article{Huang2020,
  author = {{Huang}, L. and {Han}, Y. and {Liu}, J. and {He}, X. and {Li}, J.},
  title = {Ab Initio Prediction of the Phase Transition for Solid Ammonia at High Pressures},
  journal = {Scientific Reports}, year = 2020, volume = 10, number = 1,
  pages = {7546}, doi = {10.1038/s41598-020-64030-3}}

@ARTICLE{Benedict2014,
  author = {{Benedict}, L.~X. and {Driver}, K.~P. and {Hamel}, S. and {Militzer}, B. and {Qi}, T. and {Correa}, A.~A. and {Saul}, A. and {Schwegler}, E.},
  title = {Multiphase equation of state for carbon addressing high pressures and temperatures},
  journal = {Physical Review B}, year = 2014, volume = 89, number = 22, pages = {224109},
  doi = {10.1103/PhysRevB.89.224109}
}

@TECHREPORT{McHardy2018,
  author = {{McHardy}, J.~D.},
  title = {An Introduction to the Theory and Use of {SESAME} Equations of State},
  institution = {Los Alamos National Laboratory}, number = {LA-14503}, year = 2018, month = nov,
  doi = {10.2172/1487368}
}

@ARTICLE{Hoerl1970,
  author = {{Hoerl}, A.~E. and {Kennard}, R.~W.},
  title = {Ridge Regression: Biased Estimation for Nonorthogonal Problems},
  journal = {Technometrics}, year = 1970, volume = 12, number = 1, pages = {55--67},
  doi = {10.1080/00401706.1970.10488634}
}

@article{Trusler2011,
  author = {{Trusler}, J.~P.~M.},
  title = {Equation of State for Solid Phase {I} of Carbon Dioxide Valid for Temperatures up to 800 {K} and Pressures up to 12 {GPa}},
  journal = {Journal of Physical and Chemical Reference Data}, year = 2011, volume = 40, number = 4,
  pages = {043105}, doi = {10.1063/1.3664915}}

@article{Nellis1988,
  author = {{Nellis}, W.~J. and {Hamilton}, D.~C. and {Holmes}, N.~C. and {Radousky}, H.~B. and
    {Ree}, F.~H. and {Mitchell}, A.~C. and {Nicol}, M.},
  title = {The Nature of the Interior of {Uranus} Based on Studies of Planetary Ices at High Dynamic
    Pressure},
  journal = {Science}, year = 1988, volume = 240, number = 4853,
  pages = {779--781}, doi = {10.1126/science.240.4853.779}}

@article{Hubbard1991,
  author = {{Hubbard}, W.~B. and {Nellis}, W.~J. and {Mitchell}, A.~C. and {Holmes}, N.~C. and
    {Limaye}, S.~S. and {McCandless}, P.~C.},
  title = {Interior Structure of {Neptune}: Comparison with {Uranus}},
  journal = {Science}, year = 1991, volume = 253, number = 5020,
  pages = {648--651}, doi = {10.1126/science.253.5020.648}}

@article{Nellis1997,
  author = {{Nellis}, W.~J. and {Holmes}, N.~C. and {Mitchell}, A.~C. and {Hamilton}, D.~C. and
    {Nicol}, M.},
  title = {Equation of state and electrical conductivity of ``synthetic {Uranus},'' a mixture of
    water, ammonia, and isopropanol, at shock pressure up to 200 {GPa} (2 {Mbar})},
  journal = {Journal of Chemical Physics}, year = 1997, volume = 107, number = 21,
  pages = {9096--9100}, doi = {10.1063/1.475200}}

@article{Trusler2012,
  author = {{Trusler}, J.~P.~M.},
  title = {Erratum: Equation of State for Solid Phase {I} of Carbon Dioxide Valid for Temperatures up
    to 800 {K} and Pressures up to 12 {GPa}},
  journal = {Journal of Physical and Chemical Reference Data}, year = 2012, volume = 41, number = 3,
  pages = {039901}, doi = {10.1063/1.4745598}}

@article{Ninet2009,
  author = {{Ninet}, S. and {Datchi}, F. and {Klotz}, S. and {Hamel}, G. and {Loveday}, J.~S. and
    {Nelmes}, R.~J.},
  title = {Hydrogen bonding in {ND$_3$} probed by neutron diffraction to 24 {GPa}},
  journal = {Physical Review B}, year = 2009, volume = 79, number = 10,
  pages = {100101}, doi = {10.1103/PhysRevB.79.100101}}

@article{Xiao2021,
  author = {{Xiao}, X. and {Trusler}, J.~P.~M. and {Yang}, X. and {Thol}, M. and {Al Ghafri}, S.~Z.~S. and {Rowland}, D. and {May}, E.~F.},
  title = {Equation of State for Solid Benzene Valid for Temperatures up to 470 {K} and Pressures up to 1800 {MPa}},
  journal = {Journal of Physical and Chemical Reference Data}, year = 2021, volume = 50, number = 4,
  pages = {043104}, doi = {10.1063/5.0065786}}

@ARTICLE{Tollefson2021,
  author  = {Tollefson, J. and de Pater, I. and Molter, E. M. and Sault, R. J. and Butler, B. J. and
             Luszcz-Cook, S. and DeBoer, D.},
  title   = {Neptune's Spatial Brightness Temperature Variations from the {VLA} and {ALMA}},
  journal = {Planetary Science Journal},
  volume  = {2},
  number  = {3},
  pages   = {105},
  year    = {2021},
  doi     = {10.3847/PSJ/abf837}
}

@ARTICLE{DodsonRobinson2009,
  author  = {Dodson-Robinson, S. E. and Willacy, K. and Bodenheimer, P. and Turner, N. J. and
             Beichman, C. A.},
  title   = {Ice Lines, Planetesimal Composition and Solid Surface Density in the Solar Nebula},
  journal = {Icarus},
  volume  = {200},
  number  = {2},
  pages   = {672--693},
  year    = {2009},
  doi     = {10.1016/j.icarus.2008.11.023}
}

@ARTICLE{Pollack1996Icarus,
  author  = {Pollack, J. B. and Hubickyj, O. and Bodenheimer, P. and Lissauer, J. J. and
             Podolak, M. and Greenzweig, Y.},
  title   = {Formation of the Giant Planets by Concurrent Accretion of Solids and Gas},
  journal = {Icarus},
  volume  = {124},
  number  = {1},
  pages   = {62--85},
  year    = {1996},
  doi     = {10.1006/icar.1996.0190}
}

@ARTICLE{Owen1999Nature,
  author  = {Owen, T. and Mahaffy, P. and Niemann, H. B. and Atreya, S. and Donahue, T. and
             Bar-Nun, A. and de Pater, I.},
  title   = {A Low-Temperature Origin for the Planetesimals that Formed {Jupiter}},
  journal = {Nature},
  volume  = {402},
  number  = {6759},
  pages   = {269--270},
  year    = {1999},
  doi     = {10.1038/46232}
}

@ARTICLE{CanoAmoros2024,
  author  = {{Cano Amoros}, M. and Nettelmann, N. and Tosi, N. and Baumeister, P. and
             Rauer, H.},
  title   = {{H$_2$--H$_2$O} Demixing in {Uranus} and {Neptune}: Adiabatic Structure Models},
  journal = {Astronomy \& Astrophysics},
  volume  = {692},
  pages   = {A152},
  year    = {2024},
  doi     = {10.1051/0004-6361/202452148}
}

@ARTICLE{Madhusudhan2023,
  author  = {Madhusudhan, N. and Sarkar, S. and Constantinou, S. and Holmberg, M. and
             Piette, A. A. A. and Moses, J. I.},
  title   = {Carbon-bearing Molecules in a Possible {Hycean} Atmosphere},
  journal = {The Astrophysical Journal Letters},
  volume  = {956},
  number  = {1},
  pages   = {L13},
  year    = {2023},
  doi     = {10.3847/2041-8213/acf577}
}

@ARTICLE{Karkoschka2011,
  author  = {Karkoschka, E. and Tomasko, M. G.},
  title   = {The Haze and Methane Distributions on {Neptune} from {HST}--{STIS} Spectroscopy},
  journal = {Icarus},
  volume  = {211},
  number  = {1},
  pages   = {780--797},
  year    = {2011},
  doi     = {10.1016/j.icarus.2010.08.013}
}

@ARTICLE{Sromovsky2011,
  author  = {Sromovsky, L. A. and Fry, P. M. and Kim, J. H.},
  title   = {Methane on {Uranus}: The Case for a Compact {CH$_4$} Cloud Layer at Low Latitudes and a
             Severe {CH$_4$} Depletion at High-Latitudes Based on Re-Analysis of {Voyager} Occultation
             Measurements and {STIS} Spectroscopy},
  journal = {Icarus},
  volume  = {215},
  number  = {1},
  pages   = {292--312},
  year    = {2011},
  doi     = {10.1016/j.icarus.2011.06.024}
}

@ARTICLE{Teanby2020,
  author  = {Teanby, N. A. and Irwin, P. G. J. and Moses, J. I. and Helled, R.},
  title   = {{Neptune} and {Uranus}: Ice or Rock Giants?},
  journal = {Philosophical Transactions of the Royal Society A},
  volume  = {378},
  number  = {2187},
  pages   = {20190489},
  year    = {2020},
  doi     = {10.1098/rsta.2019.0489}
}

@ARTICLE{Nellis1981,
  author = {{Nellis}, W.~J. and {Ree}, F.~H. and {van Thiel}, M. and {Mitchell}, A.~C.},
  title = {Shock compression of liquid carbon monoxide and methane to 90 GPa (900 kbar)},
  journal = {Journal of Chemical Physics}, year = 1981, volume = 75, number = 6,
  pages = {3055--3063}, doi = {10.1063/1.442401}}

@ARTICLE{Tabak2024,
  author = {{Tabak}, G. and {Rygg}, J.~R. and {Millot}, M. and {Kim}, Y.-J. and {Hamel}, S. and
    {Celliers}, P.~M. and {Fratanduono}, D.~E. and {Ali}, S. and {Erskine}, D. and {Boehly}, T.~R.
    and {Suer}, T.-A. and {Dasenbrock-Gammon}, N. and {Dias}, R. and {Zhang}, S. and {Hu}, S.~X.
    and {Hansen}, L.~E. and {Henderson}, B.~J. and {Zaghoo}, M. and {Ogawa}, T. and {Murayama}, D.
    and {Miyanishi}, K. and {Ozaki}, N. and {Sano}, T. and {Jeanloz}, R. and {Hicks}, D.~G. and
    {Eggert}, J.~H. and {Collins}, G.~W.},
  title = {Evidence for dissociation in shock-compressed methane},
  journal = {Physical Review B}, year = 2024, volume = 109, number = 6, pages = {064102},
  doi = {10.1103/PhysRevB.109.064102}}

@BOOK{Marsh1980,
  editor = {{Marsh}, S.~P.},
  title = {{LASL} Shock {Hugoniot} Data},
  publisher = {University of California Press}, address = {Berkeley}, year = 1980}

@ARTICLE{Li2013,
  author = {{Li}, D. and {Zhang}, P. and {Yan}, J.},
  title = {Quantum molecular dynamics simulations of the thermophysical properties of shocked liquid
    ammonia for pressures up to 1.3 TPa},
  journal = {Journal of Chemical Physics}, year = 2013, volume = 139, number = 13,
  pages = {134505}, doi = {10.1063/1.4823744}}

@ARTICLE{SaxenaFei1987,
  author = {{Saxena}, S.~K. and {Fei}, Y.},
  title = {High pressure and high temperature fluid fugacities},
  journal = {Geochimica et Cosmochimica Acta}, year = 1987, volume = 51, number = 4,
  pages = {783--791}, doi = {10.1016/0016-7037(87)90092-5}}

@ARTICLE{Belonoshko1991,
  author = {{Belonoshko}, A.~B. and {Saxena}, S.~K.},
  title = {A molecular dynamics study of the pressure-volume-temperature properties of supercritical
           fluids. II. CO$_2$, CH$_4$, CO, O$_2$, and H$_2$},
  journal = {Geochimica et Cosmochimica Acta}, year = 1991, volume = 55, number = 11,
  pages = {3191--3208}, doi = {10.1016/0016-7037(91)90483-L}}

@ARTICLE{Belonoshko1992,
  author = {{Belonoshko}, A.~B. and {Saxena}, S.~K.},
  title = {A unified equation of state for fluids of C-H-O-N-S-Ar composition and their mixtures up
           to very high temperatures and pressures},
  journal = {Geochimica et Cosmochimica Acta}, year = 1992, volume = 56, number = 10,
  pages = {3611--3626}, doi = {10.1016/0016-7037(92)90157-E}}

@ARTICLE{Duan1992a,
  author = {{Duan}, Z. and {M{\o}ller}, N. and {Weare}, J.~H.},
  title = {An equation of state for the CH$_4$-CO$_2$-H$_2$O system. I. Pure systems from 0 to
           1000$^\circ$C and 0 to 8000 bar},
  journal = {Geochimica et Cosmochimica Acta}, year = 1992, volume = 56, number = 7,
  pages = {2605--2617}, doi = {10.1016/0016-7037(92)90347-L}}

@ARTICLE{Duan1992b,
  author = {{Duan}, Z. and {M{\o}ller}, N. and {Weare}, J.~H.},
  title = {Molecular dynamics simulation of PVT properties of geological fluids and a general
           equation of state of nonpolar and weakly polar gases up to 2000 K and 20,000 bar},
  journal = {Geochimica et Cosmochimica Acta}, year = 1992, volume = 56, number = 10,
  pages = {3839--3845}, doi = {10.1016/0016-7037(92)90175-I}}

@ARTICLE{Shmonov1993,
  author = {{Shmonov}, V.~M. and {Sadus}, R.~J. and {Franck}, E.~U.},
  title = {High-pressure phase equilibria and supercritical $pVT$ data of the binary water + methane
           mixture to 723 K and 200 MPa},
  journal = {Journal of Physical Chemistry}, year = 1993, volume = 97, number = 35,
  pages = {9054--9059}, doi = {10.1021/j100137a036}}

@ARTICLE{Abdulagatov1996,
  author = {{Abdulagatov}, I.~M. and {Bazaev}, A.~R. and {Gasanov}, R.~K. and {Ramazanova}, A.~E.},
  title = {Measurements of the $(p, \rho, T)$ properties and virial coefficients of pure water,
           methane, $n$-hexane, $n$-octane, benzene, and of their aqueous mixtures in the
           supercritical region},
  journal = {Journal of Chemical Thermodynamics}, year = 1996, volume = 28, number = 9,
  pages = {1037--1057}, doi = {10.1006/jcht.1996.0089}}

@ARTICLE{Seitz1996,
  author = {{Seitz}, J.~C. and {Blencoe}, J.~G.},
  title = {Volumetric properties for $\{(1-x)$CO$_2+x$CH$_4\}$, $\{(1-x)$CO$_2+x$N$_2\}$, and
           $\{(1-x)$CH$_4+x$N$_2\}$ at the pressures (19.94, 29.94, 39.94, 59.93, 79.93, and 99.93)
           MPa and the temperature 673.15 K},
  journal = {Journal of Chemical Thermodynamics}, year = 1996, volume = 28, number = 11,
  pages = {1207--1213}, doi = {10.1006/jcht.1996.0107}}

@ARTICLE{Churakov2003,
  author = {{Churakov}, S.~V. and {Gottschalk}, M.},
  title = {Perturbation theory based equation of state for polar molecular fluids. I. Pure fluids},
  journal = {Geochimica et Cosmochimica Acta}, year = 2003, volume = 67, number = 13,
  pages = {2397--2414}, doi = {10.1016/S0016-7037(02)01347-9}}

@ARTICLE{Zhang2007,
  author = {{Zhang}, C. and {Duan}, Z. and {Zhang}, Z.},
  title = {Molecular dynamics simulation of the CH$_4$ and CH$_4$-H$_2$O systems up to 10 GPa and
           2573 K},
  journal = {Geochimica et Cosmochimica Acta}, year = 2007, volume = 71, number = 8,
  pages = {2036--2055}, doi = {10.1016/j.gca.2007.01.017}}

@ARTICLE{Kolesnikov2009,
  author = {{Kolesnikov}, A. and {Kutcherov}, V.~G. and {Goncharov}, A.~F.},
  title = {Methane-derived hydrocarbons produced under upper-mantle conditions},
  journal = {Nature Geoscience}, year = 2009, volume = 2, number = 8, pages = {566--570},
  doi = {10.1038/ngeo591}}

@ARTICLE{Mulford2014,
  author = {{Mulford}, R. and {Swift}, D.~C. and {Hamel}, S.},
  title = {Equation of state of ammonia},
  journal = {Journal of Physics Conference Series}, year = 2014, volume = 500, number = 7,
  pages = {072001}, doi = {10.1088/1742-6596/500/7/072001}}

@ARTICLE{Pimputkar2016,
  author = {{Pimputkar}, S. and {Nakamura}, S.},
  title = {Decomposition of supercritical ammonia and modeling of supercritical
           ammonia--nitrogen--hydrogen solutions with applicability toward ammonothermal conditions},
  journal = {Journal of Supercritical Fluids}, year = 2016, volume = 107, pages = {17--30},
  doi = {10.1016/j.supflu.2015.07.032}}

@ARTICLE{Steigerwald2018,
  author = {{Steigerwald}, T.~G. and {Balouschek}, J. and {Hertweck}, B. and {Kimmel}, A.-C.~L. and
            {Alt}, N.~S.~A. and {Schluecker}, E.},
  title = {In situ investigation of decomposing ammonia and ammonobasic solutions under supercritical
           conditions via UV/vis and Raman spectroscopy},
  journal = {Journal of Supercritical Fluids}, year = 2018, volume = 134, pages = {96--105},
  doi = {10.1016/j.supflu.2017.12.028}}

@ARTICLE{Jiang2022,
  author = {{Jiang}, S. and {Guo}, T. and {Yu}, Y.-X. and {Hu}, J.},
  title = {Molecular dynamics simulation and a cubic equation of state of supercritical methane up to
           3000 K and 3000 MPa},
  journal = {International Journal of Thermophysics}, year = 2022, volume = 43, number = 2,
  pages = {22}, doi = {10.1007/s10765-021-02952-4}}

@PHDTHESIS{Steigerwald2024,
  author = {{Steigerwald}, T.~G.},
  title = {In situ-Messungen von thermodynamischen Zustandsgr{\"o}{\ss}en im ammonothermalen Prozess},
  school = {Friedrich-Alexander-Universit{\"a}t Erlangen-N{\"u}rnberg}, year = 2024,
  note = {urn:nbn:de:101:1-2411150440592.978082335000}, url = {https://d-nb.info/1348370785/34}}

@ARTICLE{Gupta2026,
  author = {{Gupta}, A. and {Guo}, A. and {Deng}, J.},
  title = {Ammonia-hydrogen phase equilibria in planetary envelopes from first-principles-based
           machine-learning molecular dynamics},
  journal = {arXiv e-prints}, year = 2026, pages = {arXiv:2610.27136}, eprint = {2610.27136},
  archivePrefix = {arXiv}, primaryClass = {astro-ph.EP}, doi = {10.48550/arXiv.2610.27136}}

@article{Ross1981,
    author = {Ross, Marvin},
    title = {{The ice layer in Uranus and Neptune---diamonds in the sky?}},
    journal = {Nature},
    year = {1981},
    volume = {292},
    pages = {435--436},
    doi = {10.1038/292435a0}
}

@article{Benedetti1999,
    author = {Benedetti, Laura Robin and Nguyen, Jeffrey H. and Caldwell, Wendell A. and Liu, Hongjian and Kruger, Michael and Jeanloz, Raymond},
    title = {{Dissociation of CH$_4$ at High Pressures and Temperatures: Diamond Formation in Giant Planet Interiors?}},
    journal = {Science},
    year = {1999},
    volume = {286},
    number = {5437},
    pages = {100--102},
    doi = {10.1126/science.286.5437.100}
}

@article{Kraus2017,
    author = {Kraus, D. and Vorberger, J. and Pak, A. and Hartley, N. J. and Fletcher, L. B. and Frydrych, S. and others},
    title = {{Formation of diamonds in laser-compressed hydrocarbons at planetary interior conditions}},
    journal = {Nature Astronomy},
    year = {2017},
    volume = {1},
    pages = {606--611},
    doi = {10.1038/s41550-017-0219-9}
}

@article{Frost2024,
    author = {Frost, Mungo and McWilliams, R. Stewart and Bykova, Elena and Bykov, Maxim and Husband, Rachel J. and Andriambariarijaona, Leon M. and others},
    title = {{Diamond precipitation dynamics from hydrocarbons at icy planet interior conditions}},
    journal = {Nature Astronomy},
    year = {2024},
    volume = {8},
    pages = {174--181},
    doi = {10.1038/s41550-023-02147-x}
}

@techreport{Lyon1992,
    author = {Lyon, S. P. and Johnson, J. D.},
    title = {{SESAME: The Los Alamos National Laboratory Equation of State Database}},
    institution = {Los Alamos National Laboratory},
    number = {LA-UR-92-3407},
    year = {1992},
    address = {Los Alamos, NM}
}

@ARTICLE{Eckl2008,
  author = {{Eckl}, B. and {Vrabec}, J. and {Hasse}, H.},
  title = {An optimised molecular model for ammonia},
  journal = {Molecular Physics}, year = 2008, volume = 106, number = 8, pages = {1039--1046},
  doi = {10.1080/00268970802112137}}

@ARTICLE{Thol2016,
  author = {{Thol}, M. and {Rutkai}, G. and {K{\"o}ster}, A. and {Lustig}, R. and {Span}, R. and
    {Vrabec}, J.},
  title = {Equation of State for the Lennard-Jones Fluid},
  journal = {Journal of Physical and Chemical Reference Data}, year = 2016, volume = 45,
  number = 2, pages = {023101}, doi = {10.1063/1.4945000}}

@ARTICLE{Swift2011,
  author = {{Swift}, D.~C.},
  title = {Mass-Radius Relationships for Exoplanets II: Grueneisen Equation of State for Ammonia},
  journal = {arXiv e-prints}, year = 2011, pages = {arXiv:1110.3066}, eprint = {1110.3066},
  archivePrefix = {arXiv}, primaryClass = {astro-ph.EP}, doi = {10.48550/arXiv.1110.3066},
  note = {LLNL-JRNL-505357}}

@ARTICLE{Gauthier1988,
  author = {{Gauthier}, M. and {Pruzan}, Ph. and {Chervin}, J.~C. and {Polian}, A.},
  title = {Brillouin study of liquid and solid ammonia up to 20 {GPa}},
  journal = {Solid State Communications}, year = 1988, volume = 68, number = 1,
  pages = {149--153}, doi = {10.1016/0038-1098(88)90263-3}}
\bibliographystyle{aasjournalv7}
\end{document}